\documentclass[11pt]{article}

\usepackage[letterpaper,margin=1in]{geometry}
\usepackage[T1]{fontenc}
\usepackage{lmodern}
\usepackage[utf8]{inputenc}
\usepackage{amsmath,amssymb,amsthm,mathtools}
\usepackage{bm}
\usepackage{aliascnt}
\usepackage{microtype}
\usepackage{enumitem}
\usepackage{mleftright}
\usepackage{booktabs}
\usepackage{float}
\usepackage{xcolor}
\usepackage[authoryear]{natbib}
\usepackage{hyperref}
\usepackage{nicefrac}
\usepackage{tabularx}
\usepackage[capitalize,noabbrev]{cleveref}
\usepackage{algorithm}
\usepackage{algpseudocode}

\providecommand{\coloneq}{}

\renewcommand{\coloneq}{\mathrel{\vcentcolon\mkern-1.2mu=}}

\definecolor{myOrange}{RGB}{235,105,92}
\definecolor{myMaroon}{RGB}{128,0,0}
\definecolor{maroon}{rgb}{0.5,0.0,0.0}
\definecolor{heavymaroon}{rgb}{0.3,0.0,0.0}
\definecolor{mygreen}{RGB}{160,200,140}
\hypersetup{
  colorlinks=true,
  linkcolor=myOrange,
  citecolor=myMaroon,
  filecolor=cyan,
  urlcolor=mygreen,
  hypertexnames=false,
  pdftitle={A Degree-by-Degree Dichotomy for CSP Ideal Membership},
  pdfsubject={Fixed-degree ideal membership over finite rational domains}
}

\setlist[itemize]{leftmargin=1.6em,itemsep=0.25em,topsep=0.25em}
\setlist[enumerate]{leftmargin=1.8em,itemsep=0.25em,topsep=0.25em}
\allowdisplaybreaks
\def\[#1\]{\begin{align*}#1\end{align*}}
\NewDocumentCommand{\numberthis}{om}{%
  \IfNoValueTF{#1}{%
    \refstepcounter{equation}\tag{\theequation}%
  }{\tag{#1}}%
  \label{#2}%
}

\newtheorem{theorem}{Theorem}[section]
\newaliascnt{lemma}{theorem}
\newtheorem{lemma}[lemma]{Lemma}
\aliascntresetthe{lemma}
\newaliascnt{proposition}{theorem}
\newtheorem{proposition}[proposition]{Proposition}
\aliascntresetthe{proposition}
\newaliascnt{corollary}{theorem}
\newtheorem{corollary}[corollary]{Corollary}
\aliascntresetthe{corollary}
\newaliascnt{claim}{theorem}
\newtheorem{claim}[claim]{Claim}
\aliascntresetthe{claim}
\newaliascnt{remark}{theorem}

\aliascntresetthe{remark}
\theoremstyle{definition}
\newaliascnt{definition}{theorem}

\aliascntresetthe{definition}
\newaliascnt{example}{theorem}
\newtheorem{example}[example]{Example}
\aliascntresetthe{example}
\theoremstyle{plain}
\numberwithin{equation}{section}

\crefname{theorem}{Theorem}{Theorems}
\Crefname{theorem}{Theorem}{Theorems}
\crefname{lemma}{Lemma}{Lemmas}
\Crefname{lemma}{Lemma}{Lemmas}
\crefname{proposition}{Proposition}{Propositions}
\Crefname{proposition}{Proposition}{Propositions}
\crefname{corollary}{Corollary}{Corollaries}
\Crefname{corollary}{Corollary}{Corollaries}
\crefname{claim}{Claim}{Claims}
\Crefname{claim}{Claim}{Claims}
\crefname{remark}{Remark}{Remarks}
\Crefname{remark}{Remark}{Remarks}
\crefname{definition}{Definition}{Definitions}
\Crefname{definition}{Definition}{Definitions}
\crefname{example}{Example}{Examples}
\Crefname{example}{Example}{Examples}
\crefname{section}{Section}{Sections}
\Crefname{section}{Section}{Sections}
\crefname{subsection}{Section}{Sections}
\Crefname{subsection}{Section}{Sections}
\crefname{subsubsection}{Section}{Sections}
\Crefname{subsubsection}{Section}{Sections}
\crefname{appendix}{Appendix}{Appendices}
\Crefname{appendix}{Appendix}{Appendices}
\crefname{equation}{Equation}{Equations}
\Crefname{equation}{Equation}{Equations}
\crefname{algorithm}{Algorithm}{Algorithms}
\Crefname{algorithm}{Algorithm}{Algorithms}

\newcommand{\repeatthmname}{}
\newtheorem*{repeatthminner}{\repeatthmname}
\newenvironment{repeatthm}[1]{%
  \renewcommand{\repeatthmname}{\Cref{#1}}%
  \begin{repeatthminner}%
}{\end{repeatthminner}}
\newcommand{\repeatlemmaname}{}
\newtheorem*{repeatlemmainner}{\repeatlemmaname}

\newcommand{\repeatpropname}{}
\newtheorem*{repeatpropinner}{\repeatpropname}

\newcommand{\repeatcorollaryname}{}
\newtheorem*{repeatcorollaryinner}{\repeatcorollaryname}

\newcommand{\vct}[1]{\bm{#1}}
\newcommand{\mat}[1]{\mathbf{#1}}
\newcommand{\cset}[1]{\mathcal{#1}}

\newcommand{\Q}{\mathbb Q}
\newcommand{\Z}{\mathbb Z}

\newcommand{\id}{\operatorname{id}}
\newcommand{\CSP}{\operatorname{CSP}}
\newcommand{\IMP}{\operatorname{IMP}}
\newcommand{\Pol}{\operatorname{Pol}}
\newcommand{\End}{\operatorname{End}}
\newcommand{\Sol}{\operatorname{Sol}}
\newcommand{\Span}{\operatorname{span}_{\Q}}
\newcommand{\supp}{\operatorname{supp}}
\newcommand{\rank}{\operatorname{rank}}
\newcommand{\rowspan}{\operatorname{rowspan}_{\Q}}

\newcommand{\LM}{\operatorname{LM}}
\newcommand{\initial}{\operatorname{in}}
\newcommand{\arity}{\operatorname{arity}}
\newcommand{\one}{\mathbf{1}}

\title{A Dichotomy Theorem for CSP-Based Ideal Membership}

\author{%
  Akbar Rafiey\textsuperscript{1,2} \quad 
  Ashkan Soleymani\textsuperscript{3}\footnote{Work done in part during an internship at RBC Borealis.} \quad
  Patrick Jaillet\textsuperscript{3} 
  \\[2pt]
  \textsuperscript{1}NYU \quad
  \textsuperscript{2}RBC Borealis \quad
  \textsuperscript{3}MIT 
  \\
  {\tt\small akbar.rafiey@rbc.com, ar9530@nyu.edu} \qquad
  {\tt\small \{ashkanso, Jaillet\}@mit.edu} 
}

\date{}

\begin{document}
\maketitle
\vspace{-2em}

\begin{abstract}
We fully resolve the complexity classification of CSP-based ideal membership problems
over finite rational domains. For every fixed finite constraint language
and degree bound, we prove a polynomial-time versus
$\mathrm{coNP}$-complete dichotomy and give an explicit algebraic criterion for tractability. The criterion determines the
exact degree at which hardness begins, or establishes tractability
at every fixed degree. Every positive integer occurs as a threshold,
even for languages for which the all-zero assignment satisfies every
instance. In every tractable case, our algorithms compute a basis
of the bounded-degree polynomial identities and a truncated Gr\"obner basis in polynomial binary time.\footnote{A Lean~4 formalization of these results is
available at \href{https://github.com/Ashkan-Soleymani98/imp-dichotomy}{this link}.}
\end{abstract}

\section{Introduction}
\label{sec:introduction}

The ideal membership problem (IMP for short) asks whether a given polynomial $f_0$ can be expressed as a polynomial combination of given polynomials $f_1,\ldots,f_m$. Equivalently, it asks whether there exist polynomials $h_1,\ldots,h_m$ in the same polynomial ring such that
\[
  f_0=\sum_{i=1}^m h_i f_i.
\]
The set of all such polynomial combinations is the ideal generated by $f_1,\ldots,f_m$. An identity of this form certifies membership in this ideal and implies that $f_0$ vanishes at every common zero of the generators.

Constraint satisfaction provides a natural family of these problems. A constraint satisfaction problem (CSP) asks for an assignment of domain values to variables that satisfies a collection of local constraints. Over a finite rational domain, both the constraints and the requirement that each variable belongs to the domain can be expressed by polynomial equations. For example, consider the 2-SAT formula
\[
  (\neg x_1\lor x_2)\land(x_1\lor\neg x_2),
\]
where $0$ represents false and $1$ represents true. Its satisfying assignments are exactly the solutions of
\begin{equation}
\label{eq:ex-ideal}
  \begin{aligned}
    x_1(x_1-1)&=0,
    & x_2(x_2-1)&=0,\\
    x_1(1-x_2)&=0,
    & (1-x_1)x_2&=0.
  \end{aligned}
\end{equation}
The first row restricts both variables to $\{0,1\}$. On these Boolean values, the first equation in the second row excludes $(1,0)$, which falsifies the first clause; the other excludes $(0,1)$, which falsifies the second clause. The solutions are therefore $(0,0)$ and $(1,1)$. Both satisfy $x_1=x_2$, and the polynomial $f_0=x_1-x_2$ belongs to the ideal generated by the four polynomials above in \eqref{eq:ex-ideal}, as witnessed by
\[
  f_0=x_1-x_2
  =x_1(1-x_2)-(1-x_1)x_2.
\]
One the other hand, the polynomial $x_1x_2$ does not belong to this ideal since it takes
the value $1$ at the satisfying assignment $(1,1)$, which
certifies nonmembership.

More generally, for a CSP instance $\cset{P}$ over a finite rational domain,
the constraint polynomials and domain polynomials generate a radical ideal $I(\cset{P})$
consisting exactly of the polynomials that vanish on every
satisfying assignment; see \Cref{sec:semantics}.
Thus CSP-based ideal membership asks whether a given polynomial
$f_0$ is zero on every satisfying assignment.\footnote{For example, in a satisfiable instance $\cset{P}$,
a variable $x$ takes a specified value $a$ in every solution
exactly when $x-a\in I(\cset{P})$. Such a variable is called
frozen; the complexity of recognizing frozen variables was
studied by \citet{jonsson2004recognizing}.}
This interpretation also gives a certificate of nonmembership:
a satisfying assignment on which $f_0$ is nonzero.

A systematic approach to classifying these problems is to restrict the allowed constraints, as in the study of CSP complexity. This approach to ideal membership was initiated by \citet{mastrolilli2021complexity} and later developed by \cite{bulatov2022complexity}. Fix a finite domain $D\subseteq\Q$ and a finite collection $\Gamma$ of bounded arity relations on $D$, called a \emph{constraint language}. The problem $\CSP(\Gamma)$ asks whether a given instance using relations from $\Gamma$ has a satisfying assignment. For a fixed integer $d\geq 0$, the problem $\IMP_d(\Gamma)$ takes as input such an instance $\cset{P}$ and an explicitly represented rational polynomial $f_0$ of total degree at most $d$, and asks whether $f_0\in I(\cset{P})$. The domain, language, and degree bound are fixed; the instance and query polynomial form the input.

At degree zero, $\IMP_0(\Gamma)$ recovers the familiar CSP unsatisfiability as a special case:
\[
    1\in I(\cset{P})
    \quad\Longleftrightarrow\quad
    \cset{P}\text{ has no satisfying assignment}.
\]
More generally, a satisfying assignment on which \(f_0\) is nonzero certifies nonmembership. Such a certificate can be checked in polynomial time, placing $\IMP_d(\Gamma)$ in coNP.
\citet{feder1998computational} conjectured that every finite-domain problem $\CSP(\Gamma)$ is either solvable in polynomial time or NP-complete. Breakthrough works of  \cite{bulatov2017dichotomy} and \cite{zhuk2020proof} independently resolved this long-standing conjecture, thereby yielding a polynomial-time versus coNP-complete classification of $\IMP_0(\Gamma)$. Moreover, whenever \(\CSP(\Gamma)\) is \(\mathrm{NP}\)-complete, \(\IMP_d(\Gamma)\) is \(\mathrm{coNP}\)-complete for every \(d\geq0\). The remaining challenge concerns languages for which satisfiability is tractable. Positive-degree queries ask which polynomial identities hold across all solutions, and deciding these identities can be hard even when finding a solution is easy. The central open problem is to classify the complexity of CSP-based
ideal membership at every fixed degree $d$~\citep{mastrolilli2021complexity}:

\begin{quote}
\emph{
    For every fixed finite constraint language $\Gamma$ and fixed degree $d$, is $\IMP_d(\Gamma)$ either solvable in polynomial time or coNP-complete, and what determines which case holds?
}
\end{quote}

We resolve this question in full, giving a complete complexity
classification of $\IMP_d(\Gamma)$ for every finite constraint language $\Gamma$ and every fixed degree $d$. An explicit finite linear-algebraic criterion determines which problems are solvable in polynomial time and which are coNP-complete. Informally, we consider maps that preserve the constraints and send solutions into Taylor subdomains, where satisfiability remains tractable even when variables are pinned. The criterion asks whether a fixed rational linear combination of evaluations on these images recovers every polynomial value up to the prescribed degree. We prove polynomial-time solvability when this reconstruction is possible and coNP-completeness when it is not.

The dependence on degree matters even when CSP satisfiability is trivial: finding a satisfying assignment can be trivial even when deciding whether
a polynomial vanishes on all satisfying assignments is
$\mathrm{coNP}$-complete. For every integer $k \ge 1$, we construct a finite
constraint language for which the all-zero assignment satisfies every
instance, while the corresponding IMP is polynomial-time solvable for
each fixed degree bound $d < k$ and $\mathrm{coNP}$-complete for each
fixed $d \ge k$. We characterize this transition for every finite
rationally encoded constraint language and every fixed query degree.

\subsection{The Problem and Our Contribution}

Let $\Q$ denote the field of rational numbers. Fix a nonempty finite domain $D\subseteq\Q$ and a finite constraint language $\Gamma$ on $D$, meaning a finite collection of relations $R\subseteq D^r$ of fixed finite arities $r$. Fix also a nonnegative integer $d$ as the degree bound. The standard domain is $\{0,\ldots,|D|-1\}$; our proofs also apply to any fixed distinct rational labels.

\paragraph{CSP and IMP.} A CSP instance is a triple $\cset{P}\coloneq(X,D,C)$. Its $n$ variables form the set $X\coloneq\{x_1,\ldots,x_n\}$, and $C$ is its set of constraints. Each constraint $\langle s,R\rangle\in C$ has a relation $R\in\Gamma$ and an ordered scope $s\coloneq(x_{i_1},\ldots,x_{i_r})$ of the same arity. An \emph{assignment} is a map $\varphi\colon X\to D$; we write $D^X$ for the set of all such maps. It satisfies this constraint if $(\varphi(x_{i_1}),\ldots,\varphi(x_{i_r}))\in R$. A \emph{solution} satisfies every constraint, and we set
\[
  \Sol(\cset{P})\coloneq
    \{\varphi\in D^X\mid
      \varphi\text{ satisfies every constraint in }C\}.
\]
The problem $\CSP(\Gamma)$ asks whether $\Sol(\cset{P})$ is nonempty, for a given $\CSP(\Gamma)$ instance $\cset{P}$.

Write $\Q[X]$ for the polynomial ring in the variables $X$, and $\Q[X]_{\le d}$ for its subspace of polynomials of total degree at most $d$. For $f\in\Q[X]$ and $\varphi\in D^X$, the value $f(\varphi)$ means the result of substituting $x_i=\varphi(x_i)$  for every $i$. An \emph{ideal} is a linear subspace closed under multiplication by every polynomial. Define the \emph{CSP ideal} by
\[
  I(\cset{P})\coloneq
    \{f\in\Q[X]\mid
      f(\varphi)=0\text{ for every }\varphi\in\Sol(\cset{P})\}.
\]
Thus $\IMP_d(\Gamma)$ asks, given an instance $\cset{P}$ and a
polynomial $f_0\in\Q[X]_{\le d}$, whether $f_0\in I(\cset{P})$.
By \Cref{sec:semantics}, $I(\cset{P})$ is also the ideal generated
by the polynomials encoding the local constraints, together with
the domain polynomial $\prod_{a\in D}(x-a)$ for each variable $x\in X$.

The domain, language, and degree bound $d$ are fixed. The input explicitly lists all variables and constraints and represents $f_0$ as a sum of monomials with binary-encoded rational coefficients. Running time is measured in this full binary input length. We allow repeated variables in a scope as well as having variables in no constraint. 

\paragraph{Polymorphisms.} Our dichotomy classification uses operations preserving the relations. For $k\ge1$, a $k$-ary operation $t\colon D^k\to D$ is a \emph{polymorphism} of $\Gamma$ if applying it coordinatewise to any $k$ tuples of a relation in $\Gamma$ produces another tuple of that relation. It is \emph{idempotent} if $t(a,\ldots,a)=a$ for every $a\in D$. An idempotent operation is a \emph{Taylor operation} if, for every position $i\in\{1,\ldots,k\}$, there are two words $u,v\in\{x,y\}^k$ in formal symbols $x,y$, with $u_i=x$ and $v_i=y$, such that $t(u)=t(v)$ holds for every substitution of domain values for $x,y$. For example, a commutative idempotent binary operation is Taylor.

\begin{example}
Let $D=\{0,1\}$ and
$R=\{(0,0),(0,1),(1,0)\}$.
The Boolean AND operation $t(a,b)=\min\{a,b\}$ is a
polymorphism of $\{R\}$: its coordinatewise output retains
every zero of either input tuple, so it belongs to $R$.
For instance, combining $(0,1)$ and $(1,0)$ gives
\[
  \bigl(t(0,1),t(1,0)\bigr)=(0,0)\in R.
\]
Moreover, $t(a,a)=a$, so $t$ is idempotent.
Commutativity gives the Taylor identities
$t(x,y)=t(y,x)$ for the first position and
$t(y,x)=t(x,y)$ for the second.
\end{example}

Note that if $t$ is a polymorphism of $\Gamma$, then the solution set
$\Sol(\cset{P})$ of every $\CSP(\Gamma)$ instance $\cset{P}$
is closed under coordinatewise application of $t$, since
$t$ preserves every constraint.

\paragraph{Endomorphism and Taylor subdomains.} A unary polymorphism is an \emph{endomorphism}. Write $M\coloneq\End(\Gamma)$ for the set of all endomorphisms of the constraint language $\Gamma$ which is a monoid under composition. Its identity is the map $\id_D\colon D\to D$ defined by $\id_D(a)\coloneq a$ and for $h,e\in M$, our composition convention is $(h\circ e)(a)\coloneq h(e(a))$.

The \emph{singleton expansion} is $\Gamma^*\coloneq\Gamma\cup\{\{(a)\}\mid a\in D\}$. A constraint using $\{(a)\}$ pins its variable to $a$. Preserving every singleton is equivalent to idempotence. For a nonempty $A\subseteq D$, the \emph{induced language} $\Gamma|_A$ replaces each $r$-ary relation $R$ by $R\cap A^r$ and uses $A$ as its domain. Its singleton expansion $(\Gamma|_A)^*$ adds the pins to values in $A$. We call $A$ a \emph{Taylor subdomain} if $(\Gamma|_A)^*$ has a Taylor polymorphism. We call $e\in M$ \emph{covered} if its image is contained in a Taylor subdomain:
\[
  e(D)\subseteq A
  \quad\text{for some nonempty $A\subseteq D$
  such that $(\Gamma|_A)^*$ has a Taylor polymorphism.}
\]
Let $\cset{E}$ be the set of covered endomorphisms. A set $A$ witnessing coverage is a \emph{Taylor cover} of $e$, and may strictly contain $e(D)$. Every covered endomorphism sends solutions to solutions taking values in its Taylor cover. All induced domains retain their original rational labels.

\begin{samepage}
\paragraph{Solution evaluation space and spans.} Let $\cset{M}_d(X)$ denote the set of monomials in $X$ of total degree at most $d$, including the constant monomial $1$. For an assignment $\varphi\in D^X$, define its \emph{degree-$d$ evaluation vector} by
\[
  \nu_d(\varphi)\coloneq
    \bigl(m(\varphi)\bigr)_{m\in\cset{M}_d(X)}
    \in\Q^{\cset{M}_d(X)}.
\]
This vector records the values of all monomials $m \in\cset{M}_d(X)$ of degree at most $d$. For example, in the order $1,x_1,\ldots,x_n$, we have $\nu_1(\varphi)=(1,\varphi(x_1),\ldots,\varphi(x_n))^{\mathsf T}$. The notation includes \emph{all} degrees up to $d$.
\end{samepage}

We write $\Span$ for rational linear span, with the span of an empty family of coordinate vectors equal to $\{\vct{0}\}$. The \emph{solution evaluation space} is
\[
  W_d(\cset{P})\coloneq
    \Span\{\nu_d(\varphi)\mid\varphi\in\Sol(\cset{P})\}.
\]
A polynomial $f$ of degree at most $d$ belongs to the CSP ideal $I(\cset{P})$ precisely when its coefficient vector $\vct{c}_f$ is orthogonal to $W_d(\cset{P})$, i.e.,
\[
f \in I(\cset{P})
\iff
\vct{c}_f \perp W_d(\cset{P}).
\]
Thus, computing the space $W_d(\cset{P})$ allows us to characterize all
polynomials of degree at most $d$ that vanish on every
solution of $\cset{P}$.

\paragraph{Span condition and the dichotomy.} To formulate our complexity classification criterion, we extend
the evaluation-vector construction to maps $e\colon D\to D$.
Let $Z\coloneq\{z_a\mid a\in D\}$ be a fixed set of variables
indexed by the elements of $D$. Each map $e$ determines an
assignment to $Z$ by setting $z_a=e(a)$. Thus, for
$F\in\Q[Z]$, we write $F(e)\coloneq F((e(a))_{a\in D})$.
Analogously to the evaluation vectors defined for assignments
$\varphi\in D^X$, we define
\[
    \nu_d(e)\coloneq
    \bigl(m(e)\bigr)_{m\in\cset{M}_d(Z)},
    \qquad
    U_d\coloneq
    \Span\{\nu_d(e)\mid e\in\cset{E}\}
    \subseteq\Q^{\cset{M}_d(Z)}.
\]
Here, $U_d$ is the subspace spanned by the degree-$d$
evaluation vectors of covered endomorphisms.
In particular, the identity map $\id_D$ corresponds to
the assignment $z_a=a$ for every $a\in D$.
We say that the \emph{finite span condition} holds if
$\nu_d(\id_D)\in U_d$. Equivalently, there exist rational
coefficients $\lambda_e$, indexed by $e\in\cset{E}$,
such that $F(\id_D)=\sum_{e\in\cset{E}}\lambda_e F(e)$
for every $F\in\Q[Z]_{\le d}$, with the same coefficients
for all such polynomials.

\begin{theorem}[Degree-by-degree dichotomy]
\label{thm:dichotomy}
For every fixed nonempty finite rational domain $D$, finite language $\Gamma$, and integer $d\ge0$, the following statements hold.
\begin{enumerate}[itemsep=1pt]
  \item If $\nu_d(\id_D)\in U_d$, then $\IMP_d(\Gamma)$ is in $\mathrm P$.
  \item If $\nu_d(\id_D)\notin U_d$, then $\IMP_d(\Gamma)$ is coNP-complete under polynomial-time many-one reductions.
\end{enumerate}
In the first case, one can compute vector space bases of  $W_d(\cset{P})$ over $\Q$ and $I(\cset{P})\cap\Q[X]_{\le d}$,
and a set of at most $\binom{n+d}{d}$ actual solutions whose
evaluation vectors span $W_d(\cset{P})$. These algorithms have polynomial binary complexity. The finite span condition is decidable from $D,\Gamma,d$.
\end{theorem}

The two cases are disjoint and exhaustive, and both complexity
results hold unconditionally. The assumption
$\mathrm{P}\ne\mathrm{NP}$ is needed only to ensure that
the two complexity classifications are distinct.
Since $D$, $\Gamma$, and $d$ are fixed, the finite span
condition can be checked during a preprocessing step.
The stated polynomial-time bounds are measured in the
binary input length of the CSP instance and query polynomial.

\paragraph{Polynomial-time algorithms from Taylor polymorphisms.}
Our tractability proof rests on a reconstruction theorem:
when the singleton expansion $\Gamma^*$ admits a Taylor
polymorphism, the solution projections onto sets of at most
$2d$ variables determine the entire degree-$d$ solution
evaluation space $W_d(\cset{P})$. By the finite CSP dichotomy, \Cref{thm:csp},
$\CSP(\Gamma^*)$ is solvable in polynomial time. Since $\Gamma^*$ contains all singleton
relations, this algorithm can test whether a partial assignment
extends to a solution. We show that these
extension tests provide enough information to reconstruct
the degree-$d$ solution evaluation space.

\begin{theorem}
\label{thm:taylor}
If $\Gamma^*$ has a Taylor polymorphism, then $\IMP_d(\Gamma)$ is in $\mathrm P$ for every fixed $d\ge0$. The bases and set of solutions in \Cref{thm:dichotomy} can be computed in polynomial binary time. The algorithm uses ordinary $\CSP(\Gamma^*)$ queries and rational linear algebra.
\end{theorem}

The finite CSP dichotomy provides a polynomial-time algorithm
for $\CSP(\Gamma^*)$, which allows us to test whether a partial
assignment extends to a solution. To describe the information
obtained from these tests, let $S\subseteq X$ and, for any
relation $R\subseteq D^X$, define its \emph{projection} onto
$S$ by
\[
    \pi_S R\coloneq
    \{\varphi|_S\mid\varphi\in R\}
    \subseteq D^S,
\]
where $\varphi|_S$ denotes the restriction of $\varphi$ to
$S$. In particular, $\pi_S\Sol(\cset{P})$ consists of all
assignments on $S$ that extend to solutions of $\cset{P}$.

We prove that the projections $\pi_S\Sol(\cset{P})$ for
$|S|\le 2d$ determine the span of the degree-$d$ indicator
evaluation vectors, and hence $W_d(\cset{P})$. For fixed
$D$ and $d$, these projections can be computed using
polynomially many extension tests, and the corresponding
indicator space has polynomial dimension in $|X|$.
The bound $2d$ is tight in general, even for Boolean
relations defined by linear equations modulo two.

\paragraph{Degree threshold.} To describe how the complexity depends on the degree bound,
define
\[
    \kappa(\Gamma)\coloneq
    \min\{d\ge 0\mid \nu_d(\id_D)\notin U_d\},
\]
with $\kappa(\Gamma)=\infty$ if the set is empty.
Since lower-degree evaluation vectors are obtained by
discarding the higher-degree coordinates, the finite span
condition at degree $d$ also holds at every degree $d'\le d$.
Consequently, $\kappa(\Gamma)$ is the first degree at which
the condition fails, and failure persists at all higher degrees.

\begin{corollary}
\label{cor:threshold}
For every fixed $\Gamma$, the problem $\IMP_d(\Gamma)$ is in $\mathrm P$ for $d<\kappa(\Gamma)$ and is coNP-complete for $d\ge\kappa(\Gamma)$ when $\kappa(\Gamma)$ is finite. Moreover,
\[
    \kappa(\Gamma)=\infty
&\quad\Longleftrightarrow\quad
\Gamma^*\text{ has a Taylor polymorphism},\\[6pt]
\Gamma^*\text{ has no Taylor polymorphism}
&\quad\Longrightarrow\quad
\kappa(\Gamma)\leq\binom{|D|}{2}.
\]
For every integer $k\ge1$, there is a language on $\{0,\ldots,k\}$ with $\kappa(\Gamma)=k$.
\end{corollary}

To establish the last assertion, we construct in
\Cref{sec:threshold-examples}, for each $k\ge 1$,
a language whose covered endomorphisms allow reconstruction
at every degree below $k$, but for which a degree-$k$
polynomial separates the identity from all covered
endomorphisms.

\paragraph{Gr\"obner bases and membership proof.} In the tractable cases, we solve the decision problem
$\IMP_d(\Gamma)$. When membership holds, we can also obtain
an explicit representation $f_0=\sum_{i=1}^s h_i g_i$
by computing the relevant Gr\"obner basis elements
$g_1,\ldots,g_s$ and applying polynomial division.

Gr\"obner bases support ideal membership testing by
polynomial division. Let $\cset{G}(I)$ denote the reduced Gr\"obner basis of an ideal $I$ with respect to a graded lexicographic (grlex) order. Division by $\cset{G}(I)$ produces a unique fully reduced
remainder $r$, called the normal form of $f_0$, with
$f_0\in I$ if and only if $r=0$. Since grlex respects total degree, division never
increases the degree of the polynomial being reduced.
Consequently, for a query $f_0\in\Q[X]_{\le d}$,
only basis polynomials of degree at most $d$ can be used.
Define
\[
  \cset{G}_{\le d}(I)
  \coloneq
  \{g\in\cset{G}(I):\deg g\le d\}.
\]
This \emph{degree-$d$ truncation} therefore suffices to
compute the normal form and decide membership for
every degree-at-most-$d$ query, without constructing
the full Gr\"obner basis.
When the remainder is zero, division also yields
\[
  f_0
  =
  \sum_{g\in\cset{G}_{\le d}(I)} h_g g,
  \qquad
  \deg(h_g g)\le d
  \quad\text{whenever }h_g\ne0.
\]
Note that this representation uses the computed Gr\"obner basis
elements; it does not imply the same degree bound for
representations using the original constraint and domain
polynomials.
In the tractable case, we can compute all elements of degree
at most $d$ in the reduced Gr\"obner basis of $I(\cset{P})$,
using a grlex order. We prove the following result in \Cref{sec:truncated-groebner}.

\begin{theorem}[Truncated Gr\"obner bases]
\label{thm:truncated-groebner}
Fix a nonempty finite rational domain $D$, a finite language
$\Gamma$, and an integer $d\ge0$ such that
$\nu_d(\id_D)\in U_d$.
For a $\CSP(\Gamma)$ instance $\cset{P}$, let
$\cset{G}(I(\cset{P}))$ be its reduced Gr\"obner basis
in a specified grlex order.
One can compute its degree-$d$ truncation
\[
  \cset{G}_{\le d}(I(\cset{P}))
  \coloneq
  \{g\in\cset{G}(I(\cset{P})):\deg g\le d\}.
\]
Writing $\cset{G}_{\le d}(I(\cset{P}))=\{g_1,\ldots,g_s\}$,
one can also decide membership for any query
$f_0\in\Q[X]_{\le d}$ and, when $f_0\in I(\cset{P})$,
compute polynomials $h_1,\ldots,h_s\in\Q[X]$ such that
\[
  f_0=\sum_{i=1}^s h_i g_i,
  \qquad
  \deg(h_i g_i)\le d
  \quad\text{for every }i\text{ with }h_i\ne0.
\]
Both computations run in polynomial binary time.
\end{theorem}

Truncated Gr\"obner bases provide normal forms and membership
representations that are useful in algebraic proof systems
and polynomial optimization. For connections with degree
automatability of sum-of-squares (SOS) proofs and theta-body
relaxations, see \cite{raghavendra2017bit}, \citet{mastrolilli2021complexity} and
\citet[Sections~7--8 of the full version]{bulatov2022complexity}.
We discuss these applications further in the related-work
section.

\subsection{Ideas of the Proof}

The proof has three parts. We first establish reconstruction
under Taylor polymorphisms. We then use the finite span
condition to extend the resulting algorithm to general
languages. Finally, when the condition fails, we construct
a hardness reduction that preserves the query degree.

\paragraph{Reconstruction from small solution projections.}
First suppose that $\Gamma^*$ has a Taylor polymorphism.
To use this symmetry in linear algebra, we introduce indicator
coordinates. For each $S\subseteq X$ with $|S|\le d$, a block
records the restriction of an assignment to $S$: its coordinate
indexed by $a\in D^S$ is one when $\varphi|_S=a$ and zero
otherwise. Every monomial of degree at most $d$ is a linear
combination of these indicators. Thus the indicator span
determines $W_d(\cset{P})$.

These coordinates have an additional advantage: every operation
on $D$ extends multilinearly to the indicator space. If the
operation preserves the solutions, its multilinear extension
preserves their indicator span. By the cyclic-term theorem of
\citet{barto2012absorbing}, we may choose an idempotent cyclic
polymorphism $t$ of prime arity $p>|D|$. Its extension satisfies
\[
  T_t(\vct{v},\ldots,\vct{v})
  \equiv \vct{v}\pmod p
\]
for every vector $\vct{v}$ with integer coordinates.
Using the lattice of integer points, we show that every rational
subspace closed under $T_t$ is spanned by such diagonal values
with inputs from that subspace. We need this statement not only
for the solution indicator span, but also for the auxiliary
subspaces used to combine information from different blocks.

Write $H$ for the solution indicator span. For each block $S$,
let $K_S$ consist of the vectors in $H$ whose $S$-block is zero.
Adding a vector from $K_S$ leaves the $S$-block unchanged.
These subspaces are \emph{absorbing} for $T_t$: when all inputs belong
to $H$, one input from $K_S$ forces the output into $K_S$.
Sums and intersections of absorbing subspaces are also absorbing.
The spanning result therefore applies to these subspaces and,
together with multilinearity, gives the distributive law $J\cap(K+L)=(J\cap K)+(J\cap L)$ for absorbing subspaces $J,K,L\subseteq H$.

The distributive law allows information from different blocks
to be combined. If prescribed block values can be realized
in $H$ on each individual block and each pair of blocks,
then one vector in $H$ realizes all of them simultaneously.
Thus $H$ is completely determined by its projections onto
individual blocks and pairs of blocks (\Cref{lem:binary}).
Applying this statement to the solution indicator span
yields the local reconstruction theorem, \Cref{thm:local}.

Each block indexed by $S$ records assignments on at most $d$
variables, so two blocks $S,T$ depend only on assignments to
$S\cup T$, a set of size at most $2d$. Pinned CSP queries
determine which assignments on these sets extend to solutions.
Each extendible assignment supplies the corresponding
indicator block or pair of indicator blocks; their rational
spans give the projections of $H$ appearing in \Cref{thm:local}.
We describe each of these local spans by  linear
equations and stack their coefficient rows into a
polynomial-size matrix $\mat{A}_{\cset{P}}$.
The reconstruction argument guarantees that
satisfying all these local equations is equivalent to
belonging to $H$. Consequently,
\[
  \ker\mat{A}_{\cset{P}}
  =
  H
  =
  \operatorname{span}_{\Q}
  \{\eta_d(\varphi):\varphi\in\Sol(\cset{P})\}
\]
where $\eta_d(\varphi)$ is the indicator vector described
above. This is the computational meaning of reconstruction:
we obtain a linear system describing the entire solution
indicator span from the small solution projections. Thus the kernel describes exactly the span on which
the query must vanish.

Since every degree-at-most-$d$ monomial is a linear combination
of indicator coordinates, we can compute a coefficient vector
$\vct{b}$ satisfying
$f_0(\varphi)=\vct{b}^{\mathsf T}\eta_d(\varphi)$
for every assignment $\varphi$. Consequently, $f_0$ belongs
to $I(\cset{P})$ exactly when $\vct{b}^{\mathsf T}$ vanishes
on $\ker\mat{A}_{\cset{P}}$, or equivalently belongs to the
row space of $\mat{A}_{\cset{P}}$. This gives the rank test
\[
  f_0\in I(\cset{P})
  \quad\Longleftrightarrow\quad
  \rank_{\Q}
  \begin{pmatrix}
    \mat{A}_{\cset{P}}\\
    \vct{b}^{\mathsf T}
  \end{pmatrix}
  =
  \rank_{\Q}\mat{A}_{\cset{P}}.
\]
The matrix depends only on the instance; the query enters
through the additional row $\vct{b}^{\mathsf T}$.
The algorithm therefore consists of pinned CSP queries
and exact rational linear algebra. The cyclic operation
and the lattice argument justify the reconstruction but
need not be computed.

\paragraph{An algorithm using Taylor subdomains.}
Now consider a general language $\Gamma$ for which the finite
span condition holds. Applying this condition after the
substitution $x\leftarrow z_{\varphi(x)}$ gives
\[
  f_0(\varphi)
  =\sum_{e\in\cset{E}}\lambda_e f_0(e\circ\varphi)
\]
for every assignment $\varphi$ and every polynomial $f_0$
of degree at most $d$. The substitution only identifies
variables, so it does not increase degree. The coefficients
$\lambda_e$ depend only on the fixed language and degree.

For each covered endomorphism $e$, choose a Taylor cover
$A_e\supseteq e(D)$. If $\varphi$ is a solution, then
$e\circ\varphi$ is a solution of $\cset{P}|_{A_e}$.
The preceding algorithm applies to each of these restricted
instances. If $f_0$ vanishes on all their solutions, $f_0(\varphi)
  =\sum_{e\in\cset{E}}\lambda_e f_0(e\circ\varphi)$ shows that it vanishes on every original
solution. Conversely, every restricted solution is an
original solution. This proves that the finitely many
Taylor-subdomain computations decide the original query.

\paragraph{Hardness without increasing the degree.}
When the span condition fails, rational linear separation
gives a polynomial $F\in\Q[Z]_{\le d}$ that vanishes on every
covered endomorphism but is nonzero at the identity.
Choose $e\in M$ with $F(e)\ne0$ minimizing $|Me|$ with $Me:=\{u\circ e:u\in M\}$.
Since $e$ is not covered, $B:=e(D)$ is contained in no Taylor
subdomain. We prove that the CSP on domain $D$ with additional
singleton pins to values in $B$ is NP-complete.

The difficulty is to remove these added pins while retaining
their meaning. Replace a variable pinned to $b$ by the
canonical variable $z_b$, and add fixed constraints ensuring
that the values of the canonical variables describe an
endomorphism $h$ of $\Gamma$. The replaced pin now receives
$h(b)$, which need not equal $b$. We choose the target query
\[
  G(Z):=F\bigl((z_{e(a)})_{a\in D}\bigr),
  \qquad G(h)=F(h\circ e).
\]
If a target solution has $G(h)\ne0$, then minimality of $|Me|$
and the inclusion $M(h\circ e)\subseteq Me$ force equality.
Hence some $k\in M$ satisfies
\[
  k\circ h\circ e=e.
\]
Thus $k(h(b))=b$ for every $b\in B$. Applying $k$ to all
target values preserves the constraints and restores the
source pins.

Conversely, a source solution extends to a target solution
by assigning $z_a=a$, giving $G=F(e)\ne0$. Source
satisfiability is therefore equivalent to the existence
of a target solution on which $G$ is nonzero. Taking
complements yields coNP-hardness. Finally, the substitution
defining $G$ only identifies variables, so $\deg G\le d$:
hardness holds at the same degree where the span condition
fails.

\subsection{Related Work and Organization}

In general, the IMP is a very hard problem. In its unrestricted form over $\Q$, the IMP is
$\mathrm{EXPSPACE}$-complete: \citet{mayr1982complexity} proved
the exponential-space lower bound, and \citet{mayr1989membership}
established the matching upper bound. Membership identities
can also require multiplier polynomials $h_i$ of degree doubly
exponential in the number of variables, even when the input
polynomials have bounded degree~\citep{mayr1982complexity}.

For finite-domain CSPs, \citet{jefferson2013representing} studied polynomial representations of constraints and showed that degree-truncated variants of Buchberger's algorithm can simulate local-consistency methods in polynomial time when the domain size and consistency level are fixed.

\citet{mastrolilli2021complexity} initiated the systematic complexity study of
the IMP for Boolean constraint languages.
\citet{bharathi2022ideal} developed Gr\"obner-basis
algorithms for three-element dual-discriminator languages.
\citet{bharathi2025ideal} established tractability for Boolean
minority languages and extended the dual-discriminator result
to arbitrary finite domains.
The degree-by-degree Boolean classification, including the
remaining degree-one case, was completed by
\citet{bortolotti2026ideal}, who also developed reductions
for the construction of Polynomial Calculus proofs.

\citet{bulatov2022complexity} developed the algebraic approach to
CSP-based ideal membership over larger domains, using
primitive-positive constructions and polymorphisms.
They proved tractability for semilattice, dual-discriminator,
and prime-field affine languages.
\citet{bulatov2026ideal} extended the affine result to
finite Abelian groups. Our Taylor reconstruction theorem establishes tractability
uniformly whenever the singleton expansion has a Taylor
polymorphism.
Our criterion applies to arbitrary finite rational domains
and determines the complexity at each prescribed query degree.
In particular, our pin-recovery reduction preserves this degree,
whereas earlier reductions eliminating singleton constraints
can increase it.

The constructive output also extends earlier Gr\"obner-basis
algorithms.
\citet[Section~6.3 of the full version]{bulatov2022complexity} gave
a framework for computing truncated grlex Gr\"obner bases
by searching for ideal relations with unknown coefficients.
Our computed basis of $I(\cset{P})\cap\Q[X]_{\le d}$
allows these searches to be performed by rational linear
algebra at the same degree.
Thus truncated Gr\"obner-basis computation extends to every
tractable case of \Cref{thm:dichotomy}.
\Cref{sec:truncated-groebner} gives a direct conversion and
the corresponding hardness implication.

Ideal membership also connects the classification to algebraic
proof systems. Polynomial Calculus derives a query polynomial
from the original constraint equations \citep{clegg1996using}. An SOS certificate
modulo the vanishing ideal expresses the query as a sum of
polynomial squares modulo that ideal.
\citet{atserias2019proof} studied how CSP reductions preserve
refutation complexity and gave alternative proofs of the
bounded-width characterization via constant-degree refutations
in Polynomial Calculus over the reals and in SOS.
For SOS proof search, however, low degree alone does not
guarantee small coefficients \citep{odonnell2017sos}.
\citet{raghavendra2017bit} gave sufficient conditions for
coefficient bounds involving bounded-degree ideal derivations
and properties of the solution set.
\citet{bortolotti2025degree} subsequently developed
Polynomial Calculus criteria for SOS degree automatizability
that also cover refutations.
Our theorem computes a basis for the space of bounded-degree
polynomials that vanish on every solution.
Producing bounded-degree derivations of these polynomials
from the original generators is a separate requirement.

A related geometric application concerns theta bodies, which
relax the convex hull of a real variety using affine inequalities
admitting bounded-degree SOS certificates modulo its ideal
\citep{gouveia2010theta}.
Their semidefinite formulations use combinatorial moment
matrices constructed from multiplication in a quotient ring
\citep{laurent2007semidefinite}.
\citet{mastrolilli2021complexity,bulatov2022complexity} connected effective ideal
membership and Gr\"obner-basis computation to the construction
of these relaxations.
\citet{mastrolilli2026vanishing} further studied Boolean
moment SDPs strengthened by truncated vanishing identities,
including the transfer of certificates to the original equations.
Whenever the span condition holds at degree $2k$, our algorithms
compute a basis of $I(\cset{P})\cap\Q[X]_{\le 2k}$.
This basis supplies the linear equality constraints needed to
write down the order-$k$ moment relaxation augmented by all
vanishing identities through degree $2k$.
Establishing SOS automatizability additionally requires
appropriate bounds on derivations and control of numerical
complexity.

The Baker--Pixley theorem \citep{baker1975polynomial} shows that relations preserved by a near-unanimity operation are determined by their projections onto a bounded number of coordinates; see also \citet[Theorem~14]{barto2020sensitive}. Our reconstruction theorem assumes only the Taylor condition and determines the rational span of degree-at-most-$d$ evaluation vectors from projections onto at most $2d$ variables, without reconstructing the relation itself.

Our main structural inputs are the finite CSP dichotomy,
proved independently by \citet{bulatov2017dichotomy} and
\citet{zhuk2020proof}, and the cyclic-term theorem of
\citet{barto2012absorbing}.

\Cref{sec:preliminaries} fixes the ideal semantics and recalls
the required CSP results.
\Cref{sec:reconstruction,sec:taylor-algorithm} prove the Taylor
reconstruction theorem and its algorithmic consequences.
\Cref{sec:general-dichotomy} proves the finite-span dichotomy,
and \Cref{sec:threshold-examples} derives the degree threshold
and constructs languages realizing every positive threshold.
\Cref{sec:truncated-groebner} establishes the constructive
Gr\"obner-basis consequences.

\section{Preliminaries}
\label{sec:preliminaries}

Throughout, $D$, $\Gamma$, and $d$ are fixed unless a statement explicitly varies them. We write $\Z$ for the integers. All vector spaces and linear spans are over $\Q$ unless stated otherwise. We identify an assignment $\varphi\colon X\to D$ with its tuple of values in the order $x_1,\ldots,x_n$, and retain the projection notation from the introduction. The set $D^\varnothing$ contains the unique empty assignment. Thus $\pi_\varnothing R$ records whether $R$ is nonempty.

We also write $R(s)$ for a constraint $\langle s,R\rangle$. We identify a unary relation with its subset of $D$, so $\{a\}$ and $\{(a)\}$ denote the same unary relation. We keep a relation's name when restricting its table to an induced domain, even if two restricted tables coincide. This convention makes translations between the original and induced instances unambiguous. A nullary constraint has no variables and may be true or false; the arguments below include both. A variable-free instance has either its unique empty solution or no solution.

\paragraph{Notation.}
We use bold lowercase symbols for vectors and bold uppercase symbols for
matrices. Vector blocks are bold, but their scalar coordinates are not.
Vectors in matrix expressions are columns; indexed coordinate families
are understood in this sense, and a superscript $^{\mathsf T}$ denotes
transpose. A pair such as $(\vct{z}_S,\vct{z}_T)$ denotes concatenated
column blocks. We write $\vct{0}$ for a zero vector and $0$ for a scalar
or zero polynomial; $\one[\cdot]$ denotes a scalar indicator, not a vector.
Calligraphic symbols denote CSP instances and named families, including
monomial collections and polynomial bases. Domains, relations, vector
spaces, ideals, assignments, and maps keep their usual notation.

\subsection{The Ideal of a CSP Instance}
\label{sec:semantics}

We write $\langle f_1,\ldots,f_s\rangle$ for the ideal consisting of all polynomial linear combinations of the listed generators. An ideal $J$ is \emph{radical} if $f^r\in J$ for a polynomial $f$ and a positive integer $r$ implies $f\in J$.

The polynomial encoding uses two kinds of polynomials. One forces each variable to lie in $D$; the others exclude assignments that violate a constraint. For a formal variable $z$ and $a\in D$, define
\[
  \ell_a(z)\coloneq\prod_{b\in D\setminus\{a\}}\frac{z-b}{a-b},
  \qquad
  g_D(z)\coloneq\prod_{a\in D}(z-a).
\]
On $D$, the polynomial $\ell_a$ equals one at $a$ and zero elsewhere, while $g_D$ vanishes exactly on $D$. For a constraint $R(s)$ with $s=(x_{i_1},\ldots,x_{i_r})$, define
the constraint polynomial
\begin{equation*}
  h_{R(s)}
  \coloneq
  \sum_{a\in D^r\setminus R}
  \prod_{j=1}^r \ell_{a_j}(x_{i_j}).
\end{equation*}
On assignments taking values in $D$, this polynomial equals zero
when the constraint is satisfied and one otherwise, including when
variables repeat in the scope. Its total degree is at most
$r(|D|-1)$. (Note that the particular interpolating polynomial chosen does not affect $I(\cset{P})$, since the domain polynomials are included.) Together with the domain polynomials, these constraint polynomials
generate the CSP ideal
\begin{equation*}
    I(\cset{P})
  =
  \big\langle
    g_D(x)\ (x\in X),\;
    h_{R(s)}\ (\langle s,R\rangle\in C)
  \big\rangle.
\end{equation*}
Including a domain polynomial for every variable ensures that the generated ideal is radical. Indeed, $I(\cset{P})$ contains $g_D(x)=\prod_{a\in D}(x-a)$ for every $x\in X$, so its common zeros lie in the finite set $D^X$. If $I(\cset{P})$ is proper, it is therefore zero-dimensional. Moreover, each $g_D(x)$ is squarefree because its linear factors are distinct. Since $\Q$ is perfect, Proposition~8.14 of \cite{becker1993grobner} implies that $I(\cset{P})$ is radical; the unit ideal case is immediate. The finite-domain Nullstellensatz then gives the following correspondence between ideal membership and vanishing on solutions.

\begin{lemma}[Finite-domain Nullstellensatz]
\label{lem:semantics}
Let $\cset{P}$ be a $\CSP(\Gamma)$ instance over a finite domain
$D\subseteq\Q$. The following properties hold:
\begin{enumerate}
  \item \textbf{Weak Nullstellensatz.}
  \begin{equation*}
    \Sol(\cset{P})=\varnothing
    \quad\Longleftrightarrow\quad
    1\in I(\cset{P})
    \quad\Longleftrightarrow\quad
    I(\cset{P})=\Q[X].
  \end{equation*}

  \item \textbf{Strong Nullstellensatz.}
  For every $f_0\in\Q[X]$,
  \begin{equation*}
    f_0\in I(\cset{P})
    \quad\Longleftrightarrow\quad
    f_0(\varphi)=0
    \text{ for every }\varphi\in\Sol(\cset{P}).
  \end{equation*}
\end{enumerate}
\end{lemma}

\subsection{Evaluation Spaces and Binary Complexity}

There are $\binom{n+d}{d}$ monomials in $\cset{M}_d(X)$.
Fix an ordering of these monomials, for example, a grlex order. For a polynomial $f=\sum_{m\in\cset{M}_d(X)}c_m m\in\Q[X]_{\le d}$, write
$\vct{c}_f=(c_m)_{m\in\cset{M}_d(X)}\in\Q^{\cset{M}_d(X)}$
for its coefficient vector. Evaluation is then given by 
\begin{equation*}
  f(\varphi)=\vct{c}_f\cdot\nu_d(\varphi)
  \qquad(\varphi\in D^X).
\end{equation*}
Thus $f$ vanishes on every solution of $\cset{P}$ precisely
when $\vct{c}_f$ is orthogonal to $W_d(\cset{P})$. Here the
orthogonal complement is taken in $\Q^{\cset{M}_d(X)}$
with respect to the ordinary rational dot product:
\begin{equation*}
  W_d(\cset{P})^\perp
  =
  \bigl\{
    \vct{c}\in\Q^{\cset{M}_d(X)}
    \mid \vct{c}\cdot \vct{w}=0
    \text{ for every }\vct{w}\in W_d(\cset{P})
  \bigr\}.
\end{equation*}
Consequently,
\begin{equation}
  W_d(\cset{P})^\perp=\bigl\{
    \vct{c}_f\mid f\in I(\cset{P})\cap\Q[X]_{\le d}
  \bigr\}.
  \label{eq:annihilator}
\end{equation}
In particular, a basis of this orthogonal complement gives a
basis of $I(\cset{P})\cap\Q[X]_{\le d}$ by interpreting
each vector as polynomial coefficients.

Since $W_d(\cset{P})$ is spanned by solution evaluation
vectors, there exists a set $B\subseteq\Sol(\cset{P})$
with $|B|\le\binom{n+d}{d}$ such that
\begin{equation*}
  W_d(\cset{P})
  =
  \Span
  \{\nu_d(\varphi)\mid\varphi\in B\}.
\end{equation*}
For fixed $d$, this bound is polynomial in $n$. The
algorithmic challenge is to construct such a set efficiently
without enumerating all solutions.

As already discussed and observed by \cite{bulatov2022complexity},
$\IMP_d(\Gamma)$ belongs to $\mathrm{coNP}$: by
\Cref{lem:semantics}, a certificate of nonmembership is a
solution $\varphi$ with $f_0(\varphi)\ne0$. For fixed $D$,
$\Gamma$, and $d$, checking the constraints and evaluating
the explicitly represented polynomial $f_0$ can be done
in polynomial time in the full binary input length. At $d=0$, the zero polynomial always belongs to
$I(\cset{P})$, while a nonzero constant belongs to
$I(\cset{P})$ exactly when $\cset{P}$ is unsatisfiable.
Our classification includes this degree-zero case.

\subsection{Cyclic Polymorphisms and the CSP Dichotomy}

We recall two results used throughout the paper. Cyclic
polymorphisms supply the operation underlying our reconstruction argument, while the CSP dichotomy provides algorithms for testing whether partial assignments extend to solutions.

Write $\Pol(\Gamma)$ for the set of all polymorphisms of $\Gamma$.
We apply an operation $t\colon D^k\to D$ to assignments
$\varphi_1,\ldots,\varphi_k\in D^X$ coordinatewise:
\begin{equation*}
  t(\varphi_1,\ldots,\varphi_k)(x)
  \coloneq
  t(\varphi_1(x),\ldots,\varphi_k(x))
  \qquad(x\in X).
\end{equation*}
If $t\in\Pol(\Gamma)$ and the assignments are solutions of a
$\CSP(\Gamma)$-instance $\cset{P}$, the resulting assignment also
satisfies every constraint of $\cset{P}$. Thus
$\Sol(\cset{P})$ is closed under this coordinatewise action.
The same convention applies to assignments on a subset of $X$. Coordinate projections preserve every relation, and polymorphisms are closed under composition.

Recall that the singleton expansion is
$\Gamma^*=\Gamma\cup\{\{a\}\mid a\in D\}$.
A constraint using $\{a\}$ pins its variable to $a$.
Since preserving every singleton relation is equivalent to
idempotence, $\Pol(\Gamma^*)$ consists precisely of the
idempotent polymorphisms of $\Gamma$.

An operation $t\colon D^p\to D$, with $p\ge2$, is
\emph{cyclic} if
\begin{equation*}
  t(a_1,a_2,\ldots,a_p)
  =
  t(a_2,\ldots,a_p,a_1)
  \qquad(a_1,\ldots,a_p\in D).
\end{equation*}
We use the following language formulation of the cyclic-term
theorem of \citet[Theorems~4.1 and~4.2]{barto2012absorbing} \footnote{The original theorem concerns finite idempotent algebras with a Taylor term. Given a Taylor polymorphism $t$ of $\Gamma^*$, consider the algebra $(D;t)$, whose underlying set is $D$ and whose sole basic operation is $t$. The theorem provides cyclic term operations, meaning operations obtained by composing $t$ and coordinate projections. These compositions still preserve every relation of $\Gamma^*$ and are idempotent because they
preserve all singleton relations. We state this consequence
in terms of constraint languages because our assumptions and
algorithms are formulated through polymorphisms.}.

\begin{theorem}[Cyclic polymorphisms]
\label{thm:cyclic}
If $\Gamma^*$ has a Taylor polymorphism, then, for every prime $p>|D|$, it has an idempotent cyclic polymorphism of arity $p$.
\end{theorem}

We also use the following singleton form of the finite CSP
dichotomy, established by \citet{bulatov2017dichotomy} and \citet{zhuk2020proof}.

\begin{theorem}[The finite CSP dichotomy with singletons]
\label{thm:csp}
Let $\Lambda$ be a fixed finite constraint language containing all singleton relations on its finite domain. If $\Lambda$ has a Taylor polymorphism, then $\CSP(\Lambda)$ is solvable in polynomial time. If $\Lambda$ has no Taylor polymorphism, then $\CSP(\Lambda)$ is $\mathrm{NP}$-complete.
\end{theorem}

In particular, when $\Gamma^*$ has a Taylor polymorphism, we
can test whether a partial assignment extends to a solution
by adding its singleton constraints and solving the resulting
$\Gamma^*$-instance.

A finite constraint language is a \emph{core} if every
endomorphism is bijective. For ordinary CSPs, passing to a
core preserves polynomial-time tractability, as does adding
all singleton relations to a core
\citep[Proposition~4.2 and Corollary~4.8]{bulatov2005classifying}.
For ideal membership, preserving satisfiability is not enough since
restricting to a core can remove solutions on which the query
polynomial is nonzero. Transferring the query by polynomial
substitution can also increase its degree. Our hardness
reduction therefore eliminates the added singleton constraints
without increasing the query degree.

\paragraph{Examples of Taylor polymorphism.} Several familiar operations satisfy the Taylor condition:
\begin{itemize}
  \item A \emph{Mal'tsev operation} is a ternary operation $m$ satisfying
  \begin{equation*}
    m(x,y,y)=x,
    \qquad
    m(y,y,x)=x.
  \end{equation*}
  For example, Boolean parity $m(x,y,z)=x\oplus y\oplus z$, where $\oplus$ denotes addition modulo two, preserves affine equations over $\{0,1\}$.

  \item A \emph{near-unanimity operation} of arity $k\ge3$
  returns $x$ whenever at least $k-1$ of its inputs equal $x$. Boolean majority is a ternary near-unanimity operation and preserves the relations defining 2-SAT constraints.

  \item A \emph{semilattice operation} is an associative,
  commutative, idempotent binary operation. Minimum on a finite chain is an example. On $\{0,1\}$, it is Boolean conjunction and preserves Horn relations.
\end{itemize}
For comparison with standard formulations of the CSP dichotomy, an idempotent operation $w$ of arity $k\ge3$ is
\emph{weak near-unanimity} (WNU) if
\begin{equation*}
  w(y,x,\ldots,x)= w(x,y,x,\ldots,x)=\cdots=w(x,\ldots,x,y)
\end{equation*}
for all $x,y\in D$; the common value need not equal $x$.
On a finite domain, the existence of a Taylor polymorphism is
equivalent to the existence of a WNU polymorphism
\citep[Corollary~4.17]{barto2012absorbing}.
For a finite language containing all singleton relations,
the stronger requirement of WNU polymorphisms of every
sufficiently large arity characterizes \emph{bounded width}:
satisfiability can then be decided by enforcing a fixed level
of local consistency \citep{barto2014constraint}.
Our reconstruction argument applies throughout the Taylor class, without requiring bounded width or a small generating set for the solution relation.

\section{Local Reconstruction under a Taylor Operation}
\label{sec:reconstruction}

We first prove a statement about an arbitrary relation $R\subseteq D^X$ preserved by an idempotent cyclic operation of prime arity. The relation may have exponentially many tuples. The result determines a polynomial-dimensional evaluation space from its small projections.

\subsection{Indicator Coordinates and Multilinear Extensions of Polymorphisms}

Our reconstruction argument uses the multilinear extensions of polymorphisms, to be defined later. Such extensions need not exist on the monomial evaluation vectors $\nu_d(\varphi)$. We therefore introduce
indicator coordinates indexed by assignments on at most $d$
variables. These coordinates admit multilinear extensions of
operations on $D$, while all degree-at-most-$d$ monomial
evaluations can be recovered by a linear map. For polymorphisms, the extensions preserve the span of the solution indicator vectors.

Let $\cset{S}_d\coloneq\{S\subseteq X\mid |S|\le d\}$. For each $S\in\cset{S}_d$, the vector space $\Q^{D^S}$ has one coordinate for every assignment $a\in D^S$. Its standard basis vector $\vct{e}_a$ has a one in coordinate $a$ and zeros elsewhere. Set
\[
  B_d\coloneq\prod_{S\in\cset{S}_d}\Q^{D^S},
  \qquad
  N\coloneq\dim B_d=\sum_{j=0}^{\min(d,n)}\binom nj|D|^j=O_{D,d}((n+1)^d).
\]
The implicit constant depends only on $D,d$. We call the coordinate group $\Q^{D^S}$ the \emph{block} indexed by $S$. For $\vct{z}\in B_d$, write $\vct{z}_S$ for this block and $z_{S,a}$ for its coordinate indexed by $a\in D^S$. Fix an ordering of all coordinates so that $B_d$ is identified with $\Q^N$ and its integral vectors with $\Z^N$.

For $\varphi\in D^X$, define the \emph{indicator evaluation vector} $\eta_d(\varphi)\in B_d$ by
\[
  \eta_d(\varphi)_{S,a}\coloneq
    \begin{cases}
      1,&\varphi|_S=a,\\
      0,&\varphi|_S\ne a.
    \end{cases}
\]
For a relation $R\subseteq D^X$, its indicator evaluation space is
\[
  V_d(R)\coloneq\Span\{\eta_d(\varphi)\mid\varphi\in R\}.
\]
Thus $\nu_d$ records numerical monomial values, while $\eta_d$ records restrictions to small variable sets. The empty block is present and equals one on every actual assignment. General vectors in $V_d(R)$ have arbitrary rational entries. They represent linear combinations of assignments and need not be probability distributions.

Every degree-at-most-$d$ monomial is a linear combination of these indicators. For an exponent vector $\vct{\alpha}=(\alpha_1,\ldots,\alpha_n)\in\Z_{\ge0}^n$, write
\[
  x^{\vct{\alpha}}\coloneq\prod_{i=1}^n x_i^{\alpha_i},
  \qquad
  \varphi^{\vct{\alpha}}\coloneq\prod_{i=1}^n\varphi(x_i)^{\alpha_i}.
\]
Suppose $\sum_i\alpha_i\le d$, and let $S\coloneq\{x_i\mid\alpha_i>0\}$ be the set of variables used by the monomial. For each $\varphi\in D^X$, the indicator
$\eta_d(\varphi)_{S,a}$ equals one precisely when
$a=\varphi|_S$ and is zero otherwise. Consequently,
\[
  \varphi^{\vct{\alpha}}
    =\sum_{a\in D^S}\left(\prod_{x_i\in S}a(x_i)^{\alpha_i}\right)
         \eta_d(\varphi)_{S,a}.
  \numberthis{eq:monomial-lift}
\]
Define $L_d\colon B_d\to\Q^{\cset{M}_d(X)}$ as follows.
For an input vector $\vct{z}\in B_d$, the output coordinate
corresponding to each monomial $x^{\vct{\alpha}}\in\cset{M}_d(X)$
with support $S$ is
\[
  (L_d\vct{z})_{x^{\vct{\alpha}}}
  \coloneq
  \sum_{a\in D^S}
  \left(\prod_{x_i\in S}a(x_i)^{\alpha_i}\right)
  z_{S,a}.
\]
Each output coordinate is a fixed rational linear combination
of input coordinates, so $L_d$ is \emph{linear}.
Then
\[
  \nu_d(\varphi)=L_d\eta_d(\varphi),
  \qquad
  W_d(\cset{P})=L_dV_d(\Sol(\cset{P})).
  \numberthis{eq:numeric-image}
\]

The map $L_d$ recovers monomial evaluations from indicator
vectors. We next use a second property of the indicator
representation: every operation on $D$ admits a multilinear
extension to these coordinates. For polymorphisms, this
extension preserves the span of solution indicator vectors.
Our reconstruction argument exploits this closure in indicator
space, after which $L_d$ recovers the numerical evaluation space.

Let $t\colon D^k\to D$ be any operation. For each $S\in\cset{S}_d$, define a map $T_{t,S}\colon(\Q^{D^S})^k\to\Q^{D^S}$ first on standard basis vectors by
\[
  T_{t,S}(\vct{e}_{a_1},\ldots,\vct{e}_{a_k})\coloneq \vct{e}_{t(a_1,\ldots,a_k)}
  \qquad(a_1,\ldots,a_k\in D^S).
\]
Extend this rule linearly in each of its $k$ inputs. It uniquely defines a multilinear map on the block $\Q^{D^S}$, because the vectors $\vct{e}_a$ form a basis. Applying the map to each corresponding block of $k$ input vectors defines $T_t\colon B_d^k\to B_d$. That is, for $\vct{z}_1,\ldots,\vct{z}_k\in B_d$, define $T_t(\vct{z}_1,\ldots,\vct{z}_k)$
blockwise by
\[
  \bigl(T_t(\vct{z}_1,\ldots,\vct{z}_k)\bigr)_S
  \coloneq
  T_{t,S}\bigl((\vct{z}_1)_S,\ldots,(\vct{z}_k)_S\bigr)
  \qquad(S\in\cset{S}_d).
\]
Since each block map is linear in each input separately,
$T_t\colon B_d^k\to B_d$ is multilinear.

\begin{lemma}
\label{lem:lift}
For all assignments $\varphi_1,\ldots,\varphi_k$,
\[
  T_t(\eta_d(\varphi_1),\ldots,\eta_d(\varphi_k))
       =\eta_d(t(\varphi_1,\ldots,\varphi_k)).
\]
If $t$ preserves $R$, then $V_d(R)$ is closed under $T_t$.
\end{lemma}

\begin{proof}
On actual assignment vectors, each block has a single nonzero entry. The defining basis rule therefore gives the displayed identity. If the input assignments belong to $R$, preservation places the output in $R$. Expand arbitrary vectors of $V_d(R)$ as linear combinations of assignment vectors and apply multilinearity in each argument. Every resulting term lies in $V_d(R)$.
\end{proof}

This is the reason for introducing indicators. Closure of an algebraic relation becomes closure of a rational vector space under a multilinear operation, where sums, kernels, and intersections can be used directly.

\paragraph{Example: walking through the notation.}
Let $X=\{x,y\}, D=\{0,1\}, d=3.$
We identify an assignment on $\{x,y\}$ with its ordered pair
of values $(x,y)$. The set $\cset{S}_d$ lists the sets of variables that index
our coordinate blocks. Here,
\[
\cset{S}_3
=\{S\subseteq X:|S|\le 3\}
=\{\varnothing,\{x\},\{y\},\{x,y\}\}.
\]
There is no requirement that $d\le |X|$: when $d\ge |X|$,
every subset of $X$ is included.

For each $S$, the set $D^S$ consists of the assignments on $S$.
The space $\Q^{D^S}$ has one rational coordinate for
each such assignment:
\[
\begin{array}{l|l|l}
\multicolumn{1}{c|}{S}
& \multicolumn{1}{c|}{D^S}
& \multicolumn{1}{c}{\Q^{D^S}} \\ \hline
\varnothing & \{()\} & \Q \\
\{x\} & \{0,1\} & \Q^2 \\
\{y\} & \{0,1\} & \Q^2 \\
\{x,y\} & \{(0,0),(0,1),(1,0),(1,1)\} & \Q^4
\end{array}
\]
Here $()$ denotes the unique assignment on the empty set.
The notation $\Q^{D^S}$ therefore means a space of
vectors whose coordinates are labeled by assignments on $S$.

For instance, in the block indexed by $\{x,y\}$, we order
the coordinates as $(0,0),(0,1),(1,0),(1,1)$. A general
vector in this block is $\vct{v}=(v_{00},v_{01},v_{10},v_{11})^{\mathsf T},$
and the standard basis vector corresponding to the assignment
$(1,0)$ is $\vct{e}_{(1,0)}=(0,0,1,0)^{\mathsf T}.$

The full space $B_3$ collects all four blocks:
\[
B_3
=\prod_{S\in\cset{S}_3}\Q^{D^S}
=\Q\times\Q^2\times\Q^2\times\Q^4.
\]
Thus $B_3$ has dimension $1+2+2+4=9$. We write its vectors
with semicolons separating the blocks, in the order
$\varnothing,\{x\},\{y\},\{x,y\}$.

Now consider the complete assignment $\varphi(x)=1, \varphi(y)=0.$ Its indicator vector records its restriction to each set $S$:
\[
\eta_3(\varphi)
=
\bigl(
1
\,;\,
0,1
\,;\,
1,0
\,;\,
0,0,1,0
\bigr)^{\mathsf T}.
\]
In each block, the entry labeled by $\varphi|_S$ is one,
and every other entry is zero. In particular,
\[
\eta_3(\varphi)_{\{x,y\}}=(0,0,1,0)^{\mathsf T},
\qquad
\eta_3(\varphi)_{\{x,y\},(1,0)}=1.
\]
The first expression denotes an entire block; the second
denotes one coordinate within that block. For reference, the four complete assignments give
\[
\begin{array}{c|c}
\varphi & \eta_3(\varphi)\\ \hline
(0,0) & (1\,;\,1,0\,;\,1,0\,;\,1,0,0,0)^{\mathsf T}\\
(0,1) & (1\,;\,1,0\,;\,0,1\,;\,0,1,0,0)^{\mathsf T}\\
(1,0) & (1\,;\,0,1\,;\,1,0\,;\,0,0,1,0)^{\mathsf T}\\
(1,1) & (1\,;\,0,1\,;\,0,1\,;\,0,0,0,1)^{\mathsf T}
\end{array}
\]
If, for example, the solution relation is
$R=\{(0,0),(1,1)\}$, then
\[
V_3(R)
=
\left\{
\alpha\eta_3(0,0)+\beta\eta_3(1,1)
:\alpha,\beta\in\Q
\right\}.
\]
Thus $B_3$ is the ambient space, while $V_3(R)$ is the
subspace spanned by the encodings of solutions.

These indicator coordinates also determine monomial values.
For example, on every Boolean assignment $\varphi$,
\[
x(\varphi)=\eta_3(\varphi)_{\{x\},1},
\qquad
x^2y(\varphi)=\eta_3(\varphi)_{\{x,y\},(1,1)}.
\]
The second identity holds because $x^2y$ equals one exactly
when $x=y=1$, and equals zero otherwise. Although $x^2y$
has total degree three, it uses only two distinct variables.
The map $L_3$ collects such linear expressions for all
monomials of degree at most three, giving
\[
\nu_3(\varphi)=L_3\eta_3(\varphi).
\]

Finally, consider the Boolean operation $t(a,b)=a\wedge b$.
On the $\{x,y\}$ block, its multilinear extension is specified
on basis vectors by
\[
T_{t,\{x,y\}}\bigl(\vct{e}_{(1,0)},\vct{e}_{(0,1)}\bigr)
=\vct{e}_{(0,0)},
\]
because coordinatewise AND sends $(1,0)$ and $(0,1)$ to
$(0,0)$. Extending this rule linearly in each argument defines
the operation on arbitrary vectors in the block. Applying the
corresponding rule in every block gives
\[
T_t\bigl(\eta_3(1,0),\eta_3(0,1)\bigr)
=\eta_3(0,0),
\]
illustrating the identity in \Cref{lem:lift}.

\subsection{Spanning Invariant Subspaces under a Cyclic Operation}

Fix a prime $p$ and an idempotent cyclic operation $t$ of arity $p$. A \emph{linear subalgebra} $H\subseteq B_d$ is a rational vector subspace closed under $T_t$. The next lemma strengthens closure under $T_t$. It says that the products span the entire subspace. This will let us express intersections of linear ideals through products and then use multilinearity to distribute them over sums.

\begin{lemma}
\label{lem:products}
Let $p$ be prime, let $t\colon D^p\to D$ be an idempotent cyclic
operation, and let $T_t\colon B_d^p\to B_d$ be its blockwise
multilinear extension.
Suppose that $H\subseteq B_d$ is a $\Q$-vector subspace closed
under $T_t$; that is,
\[
  T_t(\vct{h}_1,\ldots,\vct{h}_p)\in H
  \qquad\text{whenever }\vct{h}_1,\ldots,\vct{h}_p\in H.
\]
Then
\[
  H=\Span
  \{T_t(\vct{h}_1,\ldots,\vct{h}_p):\vct{h}_1,\ldots,\vct{h}_p\in H\}.
\]
In fact, the diagonal products $T_t(\vct{v},\ldots,\vct{v})$ with $\vct{v}\in H\cap\Z^N$ span $H$.
\end{lemma}

\begin{proof}
    Every product of elements of $H$ belongs to $H$ by closure.
    We will prove that sufficiently many diagonal products are
    linearly independent to form a basis of $H$.

    Recall $N=\dim_{\Q}B_d$ and identify $B_d$ with $\Q^N$ using its indicator coordinates. Define 
    \[ 
        \Phi(\vct{v})\coloneq T_t(\vct{v},\ldots,\vct{v}).
    \]
    We first show for an integer vector $\vct{v}$, the vector $\Phi(\vct{v})$ and $\vct{v}$ agree modulo $p$. Let $\vct{v}\in\Z^N$. Fix a block indexed by $S$. Its coordinates are indexed by the assignments $a\in D^S$, so
    \[
      \vct{v}_S=\sum_{a\in D^S}v_{S,a}\vct{e}_a.
    \]
    By multilinearity and the definition of $T_t$,
    \[
      \Phi(\vct{v})_S
      =
      \sum_{a_1,\ldots,a_p\in D^S}
      v_{S,a_1}\cdots v_{S,a_p}\,
      \vct{e}_{t(a_1,\ldots,a_p)}.
    \]
    Here $t$ acts coordinatewise on the assignments
    $a_1,\ldots,a_p\colon S\to D$.
    We group the terms in this sum according to cyclic rotations
    of the index tuple $(a_1,\ldots,a_p)$.
    A constant tuple $(a,\ldots,a)$ contributes
    $v_{S,a}^p \vct{e}_a$, because $t$ is idempotent.
    
    Every nonconstant tuple has exactly $p$ distinct cyclic
    rotations: its orbit size divides the prime $p$, and an orbit
    of size one would make the tuple constant.
    All rotations contribute the same term. Their scalar
    coefficients agree because the factors are merely reordered,
    and their output basis vectors agree because $t$ is cyclic.
    Their combined contribution is therefore divisible by $p$.
    
    Consequently,
    \[
      \Phi(\vct{v})_S
      \equiv
      \sum_{a\in D^S}v_{S,a}^p \vct{e}_a
      \equiv
      \sum_{a\in D^S}v_{S,a}\vct{e}_a
      =\vct{v}_S
      \pmod p,
    \]
    where the second congruence is Fermat's congruence
    $c^p\equiv c\pmod p$ for integers $c$.
    This holds in every block, including the empty block. Hence
    \begin{equation}
      \Phi(\vct{v})-\vct{v}\in p\Z^N
      \qquad(\vct{v}\in\Z^N).
      \label{eq:cyclic-congruence}
    \end{equation}

    Next we are going to choose a basis that generates all integer points of $H$. The case $H=\{\vct{0}\}$ is immediate, so assume that
    $r\coloneq\dim_{\Q}H>0$. Consider
    \[
      L\coloneq H\cap\Z^N,
    \]
    the set of integer-coordinate vectors belonging to $H$.
    Clearing denominators in a rational basis of $H$ shows that
    $L$ spans $H$ over $\Q$.
    
    As a subgroup of $\Z^N$, the group $L$ has an integer basis
    $\vct{v}_1,\ldots,\vct{v}_r$. This means that every vector in $L$ is a
    unique integer linear combination of these vectors.
    They also form a rational basis of $H$.
    
    For each $i$, closure gives $\Phi(\vct{v}_i)\in H$.
    \Cref{eq:cyclic-congruence} shows that
    $(\Phi(\vct{v}_i)-\vct{v}_i)/p$ has integer coordinates.
    It also belongs to $H$, since $H$ is a rational vector space.
    Therefore
    \[
      \frac{\Phi(\vct{v}_i)-\vct{v}_i}{p}\in L.
    \]
    Because $\vct{v}_1,\ldots,\vct{v}_r$ generate all of $L$, there are integers
    $k_{ji}$ such that
    \[
      \Phi(\vct{v}_i)
      =
      \vct{v}_i+p\sum_{j=1}^r k_{ji}\vct{v}_j.
    \]
    Using a basis of the full lattice $L$ is what ensures that
    these coefficients $k_{ji}$ are integers.

    Finally, we show the diagonal products form a basis of $H$. Let $\mat{A}$ be the $r\times r$ matrix whose $i$th column records
    the coordinates of $\Phi(\vct{v}_i)$ in the basis
    $\vct{v}_1,\ldots,\vct{v}_r$. The preceding identity gives
    \[
      \mat{A}=\mat{I}_r+p\mat{K},
      \qquad \mat{K}=(k_{ji})\in\Z^{r\times r}.
    \]
    Thus
    \[
      \det \mat{A}\equiv 1\pmod p,
    \]
    so $\det \mat{A}\ne0$. Hence
    $\Phi(\vct{v}_1),\ldots,\Phi(\vct{v}_r)$ are linearly independent.
    They belong to the $r$-dimensional space $H$, so they form
    a basis of $H$.
    
    Each of these basis vectors is a diagonal product
    $T_t(\vct{v}_i,\ldots,\vct{v}_i)$ of elements of $H$. Thus diagonal
    products span $H$, and the asserted spanning statement follows.
\end{proof}

The use of the full lattice $H\cap\Z^N$ is necessary in this argument. An arbitrary rational basis with cleared denominators need not contain $(\Phi(\vct{v})-\vct{v})/p$ in its integer span. Note that we do not construct this lattice; it is used only to prove the spanning property.

\subsection{Absorbing Subspaces and Reconstruction from Projections}

Let $H\subseteq B_d$ be a $\Q$-vector subspace closed under
$T_t$. We call a subspace $J\subseteq H$ \emph{absorbing for
$T_t$} if
\[
  T_t(\vct{h}_1,\ldots,\vct{h}_p)\in J
\]
whenever all inputs belong to $H$ and at least one input
belongs to $J$. Thus a single input from $J$ forces the output
into $J$, regardless of the other inputs from $H$. For subspaces $J,K\subseteq H$, their sum is
\[
  J+K\coloneq\{\vct{j}+\vct{k}:\vct{j}\in J,\ \vct{k}\in K\},
\]
and their intersection $J\cap K$ consists of the vectors
belonging to both subspaces. If $J$ and $K$ are absorbing,
then so are $J+K$ and $J\cap K$. For the sum, this follows
by expanding the distinguished input $\vct{j}+\vct{k}$ using
multilinearity; for the intersection, apply the absorption
condition to both subspaces.

An important example is the kernel of a block projection:
\[
  K_S\coloneq\{\vct{h}\in H:\vct{h}_S=\vct{0}\}.
\]
If one input belongs to $K_S$, its $S$-block is zero.
The output then also has zero $S$-block, because $T_t$ acts
blockwise and is multilinear. Hence $K_S$ is absorbing.

We first use \Cref{lem:products} to prove a distributive
law for absorbing subspaces. We then apply that law to the
kernels $K_S$ to combine compatible block values into a
single vector.

\begin{lemma}[Distributivity of absorbing subspaces]
\label{lem:distributivity}
Let $t\colon D^p\to D$ be an idempotent cyclic operation of
prime arity, and let $T_t\colon B_d^p\to B_d$ be its blockwise
multilinear extension. Suppose that $H\subseteq B_d$ is a
$\Q$-vector subspace closed under $T_t$. Let $J,K,L\subseteq H$ be subspaces, each absorbing
for $T_t$. Then
\begin{equation*}
  \begin{aligned}
    J\cap(K+L)
      &=(J\cap K)+(J\cap L),\\
    (J+L)\cap(K+L)
      &=(J\cap K)+L.
  \end{aligned}
\end{equation*}
\end{lemma}

\begin{proof}
    We first prove $J\cap(K+L)=(J\cap K)+(J\cap L).$
    The inclusion from right to left follows directly from the
    definitions of sum and intersection. For the reverse inclusion, recall that sums and intersections
    of absorbing subspaces are absorbing. Thus $J\cap(K+L)$ is
    closed under $T_t$. By \Cref{lem:products}, it is spanned
    by vectors
    \[
      T_t(\vct{u}_1,\ldots,\vct{u}_p),
      \qquad \vct{u}_1,\ldots,\vct{u}_p\in J\cap(K+L).
    \]
    It therefore suffices to show that each such vector belongs
    to $(J\cap K)+(J\cap L)$.
    
    Since $\vct{u}_2\in K+L$ (this choice is arbitrary), write $\vct{u}_2=\vct{k}+\vct{\ell}$ with $\vct{k}\in K$ and
    $\vct{\ell}\in L$. Multilinearity in the second input gives
    \[
      T_t(\vct{u}_1,\ldots,\vct{u}_p)
      =
      T_t(\vct{u}_1,\vct{k},\vct{u}_3,\ldots,\vct{u}_p)
      +
      T_t(\vct{u}_1,\vct{\ell},\vct{u}_3,\ldots,\vct{u}_p).
    \]
    Both terms belong to $J$, because their first input
    $\vct{u}_1$ belongs to $J$ and $J$ is absorbing.
    The first term also belongs to $K$, because its second
    input is $\vct{k}\in K$; the second term belongs to $L$, because
    its second input is $\vct{\ell}\in L$. Hence the displayed sum
    belongs to
    \[
      (J\cap K)+(J\cap L).
    \]
    This proves the first identity.
    
    Applying the first identity twice gives
    \[
      \begin{aligned}
        (J+L)\cap(K+L)
          &=\bigl((J+L)\cap K\bigr)
            +\bigl((J+L)\cap L\bigr)\\
          &=(J\cap K)+(L\cap K)+L\\
          &=(J\cap K)+L,
      \end{aligned}
    \]
    where we used $L\subseteq J+L$ and $L\cap K\subseteq L$.
    This proves the second identity.
\end{proof}

\begin{lemma}[Reconstruction from pairs of blocks]
\label{lem:binary}
Let $t\colon D^p\to D$ be an idempotent cyclic operation of
prime arity, and let $T_t\colon B_d^p\to B_d$ be its blockwise
multilinear extension. Suppose that $H\subseteq B_d$ is a
$\Q$-vector subspace closed under $T_t$. A vector $\vct{z}\in B_d$ belongs to $H$ if and only if its projection onto each single block and each pair of distinct blocks belongs to the corresponding projection of $H$.
\end{lemma}

\begin{proof}
If $\vct{z}\in H$, then $\vct{z}$ itself witnesses all the required
projection conditions. For the converse, assume that the projection conditions hold.
We show that $\vct{z}\in H$. The argument proceeds by induction:
at each stage, we find a vector in $H$ matching the next
block of $\vct{z}$ while preserving agreement in all preceding blocks.

For readability, number the blocks $1,\ldots,m$.
For a vector $\vct{u}\in B_d$, write $\vct{u}_i$ for its entire $i$th block.
Define
\[
  K_i\coloneq\{\vct{u}\in H:\vct{u}_i=\vct{0}\}.
\]
Subtracting a vector in $K_i$ preserves the $i$th block.
Each $K_i$ is absorbing for $T_t$: a zero $i$th block in
one input forces the output's $i$th block to be zero,
by blockwise multilinearity. The output also belongs to $H$,
because $H$ is closed under $T_t$. Hence
\Cref{lem:distributivity} applies to these subspaces.

We construct a vector matching the blocks of $\vct{z}$ one at a
time. The single-block condition supplies a vector $\vct{h}\in H$
with $\vct{h}_1=\vct{z}_1$. Suppose, inductively, that $\vct{h}\in H$ already
matches the first $k$ blocks:
\[
  \vct{h}_i=\vct{z}_i
  \qquad(1\le i\le k),
\]
where $k<m$. We will modify $\vct{h}$ to match block $k+1$ while
preserving the first $k$ blocks.

Choose $\vct{g}\in H$ with
\[
  \vct{g}_{k+1}=\vct{z}_{k+1},
\]
using the single-block condition. For each $i\le k$, the
pair condition supplies a vector $\vct{w}^{(i)}\in H$ satisfying
\[
  \vct{w}^{(i)}_i=\vct{z}_i,
  \qquad
  \vct{w}^{(i)}_{k+1}=\vct{z}_{k+1}.
\]
Thus $\vct{h}$ and $\vct{w}^{(i)}$ agree in block $i$, while $\vct{w}^{(i)}$
and $\vct{g}$ agree in block $k+1$. Consequently,
\[
  \vct{h}-\vct{w}^{(i)}\in K_i,
  \qquad
  \vct{w}^{(i)}-\vct{g}\in K_{k+1}.
\]
Adding these differences gives
\[
  \vct{h}-\vct{g}\in K_i+K_{k+1}
  \qquad(1\le i\le k).
\]
Therefore
\[
  \vct{h}-\vct{g}\in\bigcap_{i=1}^{k}(K_i+K_{k+1}).
\]

Repeated application of the second identity in
\Cref{lem:distributivity} gives
\[
  \bigcap_{i=1}^{k}(K_i+K_{k+1})
  =
  \left(\bigcap_{i=1}^{k}K_i\right)+K_{k+1}.
\]
By the definition of a sum of subspaces, we can therefore
write
\[
  \vct{h}-\vct{g}=\vct{a}+\vct{b},
  \qquad
  \vct{a}\in\bigcap_{i=1}^{k}K_i,
  \qquad
  \vct{b}\in K_{k+1}.
\]

Now define
\[
  \vct{h}'\coloneq \vct{h}-\vct{a}=\vct{g}+\vct{b}.
\]
This vector belongs to $H$. The expression $\vct{h}-\vct{a}$ shows
that its first $k$ blocks are unchanged, because
$\vct{a}_i=\vct{0}$ for every $i\le k$. The expression $\vct{g}+\vct{b}$ shows
that its $(k+1)$st block agrees with $\vct{z}$, because
$\vct{b}_{k+1}=\vct{0}$. Explicitly,
\[
  \vct{h}'_i=\vct{z}_i\quad(1\le i\le k),
  \qquad
  \vct{h}'_{k+1}=\vct{z}_{k+1}.
\]
This completes the induction step.

After all blocks have been matched, the constructed vector
belongs to $H$ and agrees with $\vct{z}$ in every coordinate.
It is therefore $\vct{z}$ itself, proving $\vct{z}\in H$.

\end{proof}

By \Cref{lem:distributivity}, the absorbing subspaces of $H$
form a distributive lattice under sums and intersections.
The gluing step in \Cref{lem:binary} is therefore an instance
of the generalized Chinese remainder theorem; see, for example,
\citet[Corollary~5]{maszczyk2008distributive}.
If $R$ is preserved by $t$, then $V_d(R)$ is closed under
$T_t$ by \Cref{lem:lift}. Applying \Cref{lem:binary} with
$H=V_d(R)$ shows that this space is determined by its projections
onto single blocks and pairs of blocks.
This does not assert that the finite relation $R$ itself is
determined by its projections onto pairs of original variables.

\subsection{Reconstruction from Small Solution Projections}

We can now apply the block result to solution indicators. Define the one-block space for every $S\in\cset{S}_d$, and the two-block space for every pair of distinct $S,T\in\cset{S}_d$, by
\[
  V_S(R)&\coloneq\Span\{\vct{e}_a\mid a\in\pi_S R\},\\
  V_{S,T}(R)&\coloneq\Span\{(\vct{e}_{a|_S},\vct{e}_{a|_T})\mid a\in\pi_{S\cup T}R\}.
\]
These are exactly the block projections of $V_d(R)$, because each assignment contributes the indicated standard basis vectors. Computing them needs only the restrictions of $R$ to $S$ and to $S\cup T$.

\begin{theorem}[Local reconstruction]
\label{thm:local}
If $R\subseteq D^X$ is preserved by an idempotent cyclic operation of prime arity, then
\[
  V_d(R)=\{\vct{z}\in B_d\mid
    \vct{z}_S\in V_S(R)\text{ for all }S,\quad
    (\vct{z}_S,\vct{z}_T)\in V_{S,T}(R)\text{ for all }S\ne T\}.
  \numberthis{eq:local-reconstruction}
\]
In particular, the projections of $R$ on at most $2d$ variables determine $V_d(R)$ and the span of its numerical degree-at-most-$d$ evaluation vectors.
\end{theorem}

\begin{proof}
Let $t\colon D^p\to D$ be an idempotent cyclic operation
preserving $R$, where $p$ is prime.
By \Cref{lem:lift}, $V_d(R)$ is closed under $T_t$.
Projecting its spanning vectors $\eta_d(\varphi)$,
for $\varphi\in R$, onto one block or two distinct blocks
gives exactly the generators defining $V_S(R)$ and
$V_{S,T}(R)$, respectively. Since projection is linear,
these spaces are the corresponding projections of $V_d(R)$.
Therefore, \eqref{eq:local-reconstruction} follows from
\Cref{lem:binary}.

The spaces $V_S(R)$ and $V_{S,T}(R)$ depend only on
$\pi_S R$ and $\pi_{S\cup T}R$, respectively.
Since each $S\in\mathcal S_d$ has size at most $d$,
every such union $S\cup T$ has size at most $2d$.
Thus the projections of $R$ onto at most $2d$ variables
determine all these local spaces, and hence $V_d(R)$.
Finally, \eqref{eq:numeric-image} and the linearity of $L_d$
give
\[
  \operatorname{span}_{\Q}
    \{\nu_d(\varphi)\mid\varphi\in R\}
  =L_d(V_d(R)).
\]
Consequently, the same projections also determine the
numerical degree-at-most-$d$ evaluation space.

\end{proof}

The theorem includes $R=\varnothing$, when the local spaces are zero. For $d=0$ only the empty block occurs, and the statement reduces to nonemptiness. The prime supplied by \Cref{thm:cyclic} only needs to exceed $|D|$. Its coordinatewise action on $D^S$ has the same identities, regardless of the size of that power.

The bound $2d$ is optimal in general, even for Boolean
relations preserved by a Mal'tsev operation.
\begin{proposition}
\label{prop:sharp-taylor}
For every $d\ge1$, there are Boolean relations preserved by a Mal'tsev operation that have the same projections on at most $2d-1$ variables but different degree-$d$ evaluation spaces.
\end{proposition}

\begin{proof}
A parity condition on $2d$ variables is invisible on every proper projection, but splits into an equality between two degree-$d$ products. Take the full cube $\{0,1\}^{2d}$ and its even-parity subset. Both are preserved by the Mal'tsev operation $m(x,y,z)\coloneq x\oplus y\oplus z$, where $\oplus$ is addition modulo two. Every proper projection of the even-parity relation is full, since a missing bit can enforce the parity condition. The degree-$d$ polynomial
\[
  \prod_{i=1}^d(1-2x_i)-\prod_{i=d+1}^{2d}(1-2x_i)
\]
vanishes on even parity, where the two sign products agree. It does not vanish on a tuple with exactly one bit equal to one. Thus the spaces of degree-$d$ identities, and hence their evaluation spaces, differ.
\end{proof}

\section{The Taylor Algorithm}
\label{sec:taylor-algorithm}

Assume $\Gamma^*$ has a Taylor polymorphism, and fix an input instance $\cset{P}$ with variable set $X$. We now turn \Cref{thm:local} into an algorithm, including the binary complexity and the construction of actual solution witnesses.

\subsection{Computing Exact Projections}

First test whether $\cset{P}$ is satisfiable using \Cref{thm:csp}. If it is not, return $W_d(\cset{P})=\{\vct{0}\}$ and accept every query; the monomial basis of $\Q[X]_{\le d}$ is then a basis of the degree-bounded ideal. Otherwise, for every $S\subseteq X$ of size at most $2d$ and every assignment $a\in D^S$, add the singleton constraints $x=a(x)$ for $x\in S$ and test satisfiability. The resulting pinned instance is satisfiable if and only if
$a$ extends to a solution of $\cset{P}$, equivalently,
if and only if $a\in\pi_S\Sol(\cset{P})$.

The number of tests is at most
\[
  \sum_{j=0}^{\min(2d,n)}\binom nj|D|^j=O_{D,d}((n+1)^{2d}).
\]
Each test adds at most $2d$ pins and uses the fixed language $\Gamma^*$. These are queries about extendibility to a complete solution. Satisfying the constraints whose variables happen to lie in $S$ would not provide the information required by \Cref{thm:local}.

\subsection{Constructing the Linear System}

Set $R\coloneq\Sol(\mathcal P)$. Our goal is to construct
a matrix $\boldsymbol{A}_{\mathcal P}$ whose kernel is
$V_d(R)$. By \eqref{eq:local-reconstruction}, it suffices
to impose the equations defining all one-block and
two-block projection spaces.

Each local space has constant dimension for fixed $D,d$,
so its defining equations can be computed by rational
elimination. We give an explicit construction with
coefficients in $\{-1,0,1\}$ using bipartite graphs.
For two distinct blocks indexed by $S,T\in\mathcal S_d$,
each assignment in $\pi_{S\cup T}R$ contributes an edge
joining the coordinate labels of its restrictions to
$S$ and $T$. The following lemma describes the resulting
span through connected components and isolated vertices.

\begin{lemma}[Bipartite edge spans]
\label{lem:bipartite}
Let $G$ be a finite bipartite graph with disjoint vertex
sets $A,B$ and edge set $E$. For each $a\in A$, let $\vct{e}_a\in\Q^A$ be the vector with
coordinate $1$ at $a$ and coordinate $0$ at every other
vertex of $A$. Define $\vct{e}_b\in\Q^B$ similarly for $b\in B$.
Associate to each edge $ab\in E$ the vector $(\vct{e}_a,\vct{e}_b)$,
and set
\[
  L\coloneq
  \Span
  \{(\vct{e}_a,\vct{e}_b):ab\in E\}.
\]
A vector $(\vct{u},\vct{v})\in\Q^A\times\Q^B$ belongs to $L$ if and
only if both of the following conditions hold:
\begin{enumerate}
  \item Every isolated vertex has coordinate zero:
  $u_a=0$ for isolated $a\in A$, and
  $v_b=0$ for isolated $b\in B$.

  \item In each connected component containing at least
  one edge, the sum of the left coordinates equals the
  sum of the right coordinates. Explicitly, if $K$ is
  the vertex set of such a component, then
  \[
    \sum_{a\in A\cap K}u_a
    =
    \sum_{b\in B\cap K}v_b.
  \]
\end{enumerate}
\end{lemma}

\begin{proof}
We first show that the stated conditions are necessary.
An edge vector $(\vct{e}_a,\vct{e}_b)$ has coordinate $1$ at its two
endpoints and coordinate $0$ elsewhere. Its endpoints belong
to the same connected component, where it contributes $1$
to both the left and right totals. It has zero coordinates
at every isolated vertex. Thus every edge vector satisfies
the stated conditions. Since these conditions are linear
equations, every vector in their span $L$ satisfies them.

To prove sufficiency, we describe all linear equations
satisfied by the vectors in $L$. A linear functional on $\Q^A\times\Q^B$ is a map
to $\Q$ given by a fixed weighted sum of the coordinates:
\[
  F(\vct{u},\vct{v})
  =
  \sum_{a\in A}\lambda_a u_a
  +
  \sum_{b\in B}\mu_b v_b,
  \qquad \lambda_a,\mu_b\in\Q.
\]
The equation $F(\vct{u},\vct{v})=0$ holds throughout $L$ if and only if
it holds on every spanning edge vector. For an edge $ab$, $F(\vct{e}_a,\vct{e}_b)=\lambda_a+\mu_b.$ Therefore, 
\[
  F\text{ vanishes on }L
  \quad\Longleftrightarrow\quad
  \lambda_a+\mu_b=0
  \text{ for every edge }ab.
\]
Fix a connected component containing at least one edge,
and let $K$ be its vertex set. The edge equations propagate
along paths. For example, a path $a-b-a'$ gives $\lambda_a=-\mu_b=\lambda_{a'}.$ Because the component is connected, all coefficients on its
left vertices must equal a common number $c_K$, and all
coefficients on its right vertices must equal $-c_K$.
Its contribution to $F(\vct{u},\vct{v})$ is consequently
\[
  c_K\left(
    \sum_{a\in A\cap K}u_a
    -
    \sum_{b\in B\cap K}v_b
  \right).
\]
At an isolated vertex, the coefficient of $F$ is unrestricted,
because it occurs in no edge equation. Such a vertex
contributes an arbitrary multiple of its individual coordinate.

We have therefore shown that every linear functional
vanishing on $L$ is a linear combination of the component
balance expressions and the coordinates at isolated vertices.

Now let $\vct{w}=(\vct{u},\vct{v})$ satisfy the conditions in the statement.
Every component balance expression is zero at $\vct{w}$, and every
isolated coordinate is zero. Hence
\[
  F(\vct{w})=0
  \qquad\text{for every linear functional }F
  \text{ that vanishes on }L.
\]

Finally, in a finite-dimensional vector space, this property
forces $\vct{w}\in L$. Indeed, if $\vct{w}\notin L$, a basis of $L$
together with $\vct{w}$ can be extended to a basis of the ambient
space. Assigning value $1$ to $\vct{w}$ and value $0$ to all the
other basis vectors defines a linear functional that vanishes
on $L$ but does not vanish at $\vct{w}$, a contradiction.
Thus $\vct{w}\in L$, proving sufficiency.
\end{proof}

\paragraph{From solution projections to a linear system.}
Set $R\coloneq\Sol(\cset{P})$. We continue to assume that
$\Gamma^*$ has a Taylor polymorphism, so that
\Cref{thm:local} applies to $R$.
The preceding step computes the exact projections
\[
  \pi_U R=\{\varphi|_U:\varphi\in R\}
  \qquad(|U|\le 2d).
\]
Thus we know which assignments on each such $U$ extend to
complete solutions.
Recall that $\cset{S}_d=\{S\subseteq X:|S|\le d\},$ and $B_d=\prod_{S\in\cset{S}_d}\Q^{D^S}.$
A vector $\vct{z}\in B_d$ has one coordinate $z_{S,a}$ for each
$S\in\cset{S}_d$ and each assignment $a\in D^S$.
The coordinates with the same $S$ form the block $\vct{z}_S$.
For a complete assignment $\varphi$, its indicator vector is
\[
  \eta_d(\varphi)_{S,a}
  =
  \begin{cases}
    1,&\varphi|_S=a,\\
    0,&\varphi|_S\ne a.
  \end{cases}
\]
Our goal is to construct a homogeneous linear system whose
solution space is exactly
\[
  V_d(R)=
  \Span
  \{\eta_d(\varphi):\varphi\in R\}.
\]
The columns of its coefficient matrix will be indexed by the
indicator coordinates $(S,a)$. We regard these coordinate
vectors as column vectors.

\vspace{\baselineskip} 

\noindent\textit{Equations for individual blocks:}
If $a\notin\pi_S R$, no solution has restriction $a$ on $S$.
Every solution indicator therefore has coordinate zero at
$(S,a)$. For each such coordinate, include the equation $z_{S,a}=0.$ Its matrix row has a single $1$ in column $(S,a)$ and zeros
elsewhere.

\vspace{\baselineskip} 

\noindent\textit{Equations for pairs of blocks:}
Fix distinct $S,T\in\cset{S}_d$.
Construct a bipartite graph $G_{S,T}$ whose left vertices
are the labels $(S,a)$ with $a\in D^S$, and whose right
vertices are the labels $(T,b)$ with $b\in D^T$.
The support labels distinguish the two vertex sets.

For every $c\in\pi_{S\cup T}R$, include the edge joining $(S,c|_S)$ and $(T,c|_T)$. Thus two vertices are adjacent exactly when their assignments
occur together in a complete solution.
Since $|S\cup T|\le 2d$, the required edges are determined
by the projections already computed.

Each edge corresponds to a vector $(\vct{e}_a,\vct{e}_b)$ in the two
blocks. Their rational span is precisely $V_{S,T}(R)$,
the projection of $V_d(R)$ onto those blocks.
By \Cref{lem:bipartite}, membership in this edge span is
characterized by zero coordinates at isolated vertices and
one balance equation for each connected component containing
an edge.

Accordingly, for every such component with vertex set $K$,
include the equation
\[
  \sum_{\substack{a\in D^S\\(S,a)\in K}}z_{S,a}
  -
  \sum_{\substack{b\in D^T\\(T,b)\in K}}z_{T,b}
  =0.
\]
The corresponding matrix row has coefficient $1$ at the
component's left vertices, coefficient $-1$ at its right
vertices, and coefficient $0$ elsewhere.

An isolated vertex $(S,a)$ is exactly an assignment
$a\notin\pi_S R$. Indeed, if $a$ extends to a solution,
that solution supplies an incident edge.
Thus all isolated-coordinate equations were already included
among the equations for individual blocks.

\paragraph{The matrix and its kernel.}
Let $\mat{A}_{\cset{P}}$ be the coefficient matrix obtained by
stacking these equations for all blocks and all pairs of
distinct blocks. Then
\begin{claim}
\label{claim:kernel-system}
    \begin{equation}
  \ker \mat{A}_{\cset{P}}=V_d(R).
  \label{eq:kernel-system}
\end{equation}
\end{claim}

\begin{proof}[Proof of \Cref{claim:kernel-system}]
We prove both inclusions. First, let $\varphi\in R$.
Its indicator vector is zero at every unrealized coordinate.
For each pair $S,T$, its two blocks form the edge vector
corresponding to
$(\varphi|_S,\varphi|_T)$ in $G_{S,T}$.
By \Cref{lem:bipartite}, this vector satisfies every
component-balance equation.
Hence
\[
  \mat{A}_{\cset{P}}\eta_d(\varphi)=\vct{0}.
\]
Since the equations are linear, they also hold for every
rational linear combination of solution indicators.
Therefore
\[
  V_d(R)\subseteq\ker \mat{A}_{\cset{P}}.
\]

Conversely, suppose that $\mat{A}_{\cset{P}}\vct{z}=\vct{0}$.
The equations for individual blocks give
\[
  \vct{z}_S\in
  \Span\{\vct{e}_a:a\in\pi_S R\}
  =V_S(R)
  \qquad(S\in\cset{S}_d).
\]
For each pair $S\ne T$, the two blocks satisfy all
component-balance equations and have zero coordinates at
isolated vertices. By \Cref{lem:bipartite},
\[
  (\vct{z}_S,\vct{z}_T)\in V_{S,T}(R).
\]
The local reconstruction theorem, \Cref{thm:local}, now gives
$\vct{z}\in V_d(R)$. Thus
\[
  \ker \mat{A}_{\cset{P}}\subseteq V_d(R),
\]
proving the equality.
\end{proof}

\Cref{lem:bipartite} supplies explicit equations for each pair of
blocks; the local reconstruction theorem is what makes all
these local equations sufficient to describe the global span.

If $n=|X|$, the number of columns is
\[
  N=
  \sum_{j=0}^{\min(d,n)}
  \binom{n}{j}|D|^j
  =O_{D,d}((n+1)^d).
\]
Each pair graph has at most $2|D|^d$ vertices, so it contributes
a bounded number of rows for fixed $D,d$.
Consequently, $\mat{A}_{\cset{P}}$ has
$O_{D,d}((n+1)^{2d})$ rows, and all entries lie in
$\{-1,0,1\}$.

The empty block is included throughout. It has one coordinate,
indexed by the empty assignment. This coordinate equals $1$
on each actual solution indicator, but on a linear combination
$\sum_\varphi\lambda_\varphi\eta_d(\varphi)$ it equals
$\sum_\varphi\lambda_\varphi$. Its value is therefore allowed
to vary in the homogeneous system.

\paragraph{From the linear system to ideal membership.}
We next express the input polynomial in indicator coordinates.
Write
\[
  f_0=\sum_{m\in \cset{M}_d(X)}c_m m,
\]
where $\cset{M}_d(X)$ is the set of monomials of total degree at
most $d$, including the constant monomial.
For a monomial $m$, let $\supp(m)$ denote
the set of variables occurring in it.

Applying \eqref{eq:monomial-lift} to each monomial gives
a coefficient vector $\vct{b}\in B_d$. Explicitly, its coordinates
can be chosen as
\[
  b_{S,a}
  \coloneq
  \sum_{\substack{m\in \cset{M}_d(X)\\
                  \supp(m)=S}}
  c_m\,m(a).
\]
Here $m(a)$ is well defined because $a$ assigns every variable
occurring in $m$. For the constant monomial, the support is
empty and its value is $1$.

With this choice,
\[
  f_0(\varphi)=\vct{b}^{\mathsf T}\eta_d(\varphi)
  \qquad(\varphi\in D^X).
\]
Thus $f_0$ vanishes on all solutions exactly when
$\vct{b}^{\mathsf T}$ vanishes on their indicator span.
Using \eqref{eq:kernel-system}, we obtain
\[
  \begin{aligned}
    f_0\in I(\cset{P})
    &\iff
    \vct{b}^{\mathsf T}\eta_d(\varphi)=0
    \quad\text{for every }\varphi\in R\\
    &\iff
    \vct{b}^{\mathsf T}\vct{z}=0
    \quad\text{for every }\vct{z}\in\ker \mat{A}_{\cset{P}}\\
    &\iff
    \vct{b}^{\mathsf T}\in
    \rowspan \mat{A}_{\cset{P}}.
  \end{aligned}
\]
The last equivalence is the standard identity between the
row space of a matrix and the orthogonal complement of its
kernel.

Membership can therefore be tested by exact rational
linear algebra:
\[
  f_0\in I(\cset{P})
  \quad\Longleftrightarrow\quad
  \rank_{\Q}
  \begin{pmatrix}
    \mat{A}_{\cset{P}}\\
    \vct{b}^{\mathsf T}
  \end{pmatrix}
  =
  \rank_{\Q}\mat{A}_{\cset{P}}.
\]
The decision procedure thus consists of pinned CSP queries
to construct the projections, followed by a rational rank test.

\paragraph{Recovering bases of the evaluation and ideal spaces.}
The matrix $\mat{A}_{\cset{P}}$ also lets us compute bases of two
spaces: the solution evaluation space $W_d(\cset{P})$ and
the space of degree-at-most-$d$ polynomials vanishing on
all solutions.

First, compute a $\Q$-basis $\vct{z}_1,\ldots,\vct{z}_r$ of
$\ker \mat{A}_{\cset{P}}$.
Recall that $L_d$ converts indicator vectors into monomial
evaluation vectors:
\[
  \nu_d(\varphi)=L_d\eta_d(\varphi).
\]
Since $\ker \mat{A}_{\cset{P}}=V_d(\Sol(\cset{P}))$ and $L_d$
is linear, \eqref{eq:numeric-image} gives
\[
  W_d(\cset{P})
  =
  \Span
  \{L_d\vct{z}_1,\ldots,L_d\vct{z}_r\}.
\]
Thus we apply $L_d$ to the computed kernel basis and extract
a maximal linearly independent subset of the resulting
vectors. This gives a basis of $W_d(\cset{P})$.

Next, we use this evaluation space to recover the vanishing
polynomials. Fix an ordering of the monomials in $\cset{M}_d(X)$.
A polynomial
\[
  f=\sum_{m\in \cset{M}_d(X)}c_m m
\]
is represented by its coefficient vector $\vct{c}=(c_m)_m$.
For every assignment $\varphi$,
\[
  f(\varphi)=\vct{c}\cdot\nu_d(\varphi).
\]
Consequently, $f$ vanishes on all solutions exactly when
$\vct{c}$ is orthogonal to their evaluation span:
\[
  f\in I(\cset{P})\cap\Q[X]_{\le d}
  \quad\Longleftrightarrow\quad
  \vct{c}\in W_d(\cset{P})^\perp.
\]
This is the coefficient-vector interpretation of
\eqref{eq:annihilator}.

Compute a rational basis
$\vct{c}^{(1)},\ldots,\vct{c}^{(s)}$ of $W_d(\cset{P})^\perp$.
For each basis vector, form the polynomial
\[
  f_i\coloneq
  \sum_{m\in \cset{M}_d(X)}c^{(i)}_m m,
  \qquad i=1,\ldots,s.
\]
The polynomials $f_1,\ldots,f_s$ form a $\Q$-vector-space
basis of $I(\cset{P})\cap\Q[X]_{\le d}$:
they are linearly independent, and every degree-at-most-$d$
polynomial vanishing on the solutions is a rational linear
combination of them. (This vector-space basis need not be a Gr\"obner basis
of $I(\cset{P})$. \Cref{sec:truncated-groebner} shows how to use it to compute
the degree-$d$ truncation of the reduced Gr\"obner basis
in a fixed grlex order.)

\paragraph{Example.}
Let $X=\{x,y\}, D=\{0,1\}, d=1, R=\{(0,0),(1,1)\}.$
Order the indicator coordinates as $\vct{z}=(z_\varnothing,z_{x,0},z_{x,1},z_{y,0},z_{y,1})
  ^{\mathsf T}.$
Here $z_\varnothing$ denotes the unique coordinate of the
empty block, and the other subscripts abbreviate the
corresponding singleton supports.

Every assignment on either singleton support occurs in $R$,
so there are no unrealized-coordinate equations.
The graph between the empty block and the $x$-block has one
component, giving
\[
  z_\varnothing-z_{x,0}-z_{x,1}=0.
\]
The empty block and the $y$-block similarly give
\[
  z_\varnothing-z_{y,0}-z_{y,1}=0.
\]
The graph between the $x$- and $y$-blocks has two components:
one edge joins the assignments $x=0$ and $y=0$, and the other
joins $x=1$ and $y=1$. Their balance equations are
\[
  z_{x,0}-z_{y,0}=0,
  \qquad
  z_{x,1}-z_{y,1}=0.
\]
Hence
\[
  \mat{A}_{\cset{P}}=
  \begin{pmatrix}
    1&-1&-1&0&0\\
    1&0&0&-1&-1\\
    0&1&0&-1&0\\
    0&0&1&0&-1
  \end{pmatrix}.
\]

Solving these equations gives
\[
  \ker \mat{A}_{\cset{P}}
  =
  \left\{
    (\alpha+\beta,\alpha,\beta,\alpha,\beta)^{\mathsf T}
    :\alpha,\beta\in\Q
  \right\}.
\]
The two solution indicators are
\[
  \eta_1(0,0)=(1,1,0,1,0)^{\mathsf T},
  \qquad
  \eta_1(1,1)=(1,0,1,0,1)^{\mathsf T},
\]
where $\eta_1(a,b)$ denotes the encoding of the assignment
$x=a$, $y=b$. Every vector in the kernel is exactly
\[
  \alpha\eta_1(0,0)+\beta\eta_1(1,1).
\]
Thus the kernel is visibly $V_1(R)$.

For the query $f_0=x-y$, the indicator coefficient vector is
\[
  \vct{b}=(0,0,1,0,-1)^{\mathsf T}.
\]
Its transpose is the fourth row of $\mat{A}_{\cset{P}}$, so the
rank test returns membership. This agrees with the fact that
$x-y$ vanishes at both solutions.

\subsection{Bit Complexity}
\label{sec:bit-complexity}

The projection step makes polynomially many polynomial-time
CSP queries over the fixed language $\Gamma^*$. It remains
to verify that the rational linear algebra also has
polynomial binary complexity.

The matrix $\mat{A}_{\cset{P}}$ has polynomially many rows
and $N$ columns, and its entries belong to $\{-1,0,1\}$.
By Hadamard's inequality, every square minor of order
$r$ has absolute value at most $r^{r/2}$. Since $r\le N$,
these minors have bit length $O(N\log(N+1))$.
Row-space and kernel bases can be chosen with coefficients
given by ratios of appropriate pivot minors.
Fraction-free elimination computes such bases using
polynomially many operations on integers of polynomial
bit length.

The entries of $L_d$ have bit length bounded in terms
of the fixed $D,d$. Each coordinate of $\vct{b}$ is a sum
of input coefficients multiplied by fixed rational numbers.
A common denominator can therefore be obtained by
multiplying the input coefficient denominators and a
fixed denominator depending only on $D,d$. Its bit length
is at most the sum of the input denominator bit lengths,
up to a fixed additive constant. Clearing denominators
in the augmented rank test thus produces an integer
matrix with polynomial-bit entries.

More generally, an $r\times r$ integer matrix whose
entries have at most $\beta$ bits has determinant bit
length $O(r(\beta+\log(r+1)))$, again by Hadamard's
inequality. This bound gives polynomial binary complexity
for the augmented rank test. Applying $L_d$ to a kernel
basis produces a rational matrix of polynomial dimension
with polynomial-bit entries. Exact elimination then
extracts a basis of $W_d(\cset{P})$ and computes its
orthogonal complement. Interpreting the latter basis
as polynomial coefficients gives a basis of
$I(\cset{P})\cap\Q[X]_{\le d}$.
Thus both the decision and basis algorithms run in
polynomial time in the full binary input length.

The cyclic operation and the integer lattice are used
only to prove \eqref{eq:kernel-system}; neither is
computed by the algorithm. The algorithm uses pinned
CSP queries, polynomial-size graph computations,
and exact rational linear algebra.

\subsection{Recovering a Spanning Set of Actual Solutions}

The preceding construction computes a rational basis of
$W_d(\cset{P})$. Its basis vectors may be linear combinations
of solution evaluations, and need not themselves be evaluation
vectors of actual solutions. We now obtain a stronger output: a set
$B\subseteq\Sol(\cset{P})$ such that
\[
  W_d(\cset{P})
  =
  \Span
  \{\nu_d(\varphi):\varphi\in B\}.
\]
The argument uses the evaluation space and the ideal-membership
algorithm already established above.

\begin{proposition}[A spanning set of actual solution evaluations]
\label{prop:solution-basis}
Assume that the fixed language $\Gamma^*$ has a Taylor
polymorphism, and fix a degree bound $d\ge 0$.
Given an instance $\cset{P}$ on $n$ variables,
one can compute a set of solutions
$B\subseteq\Sol(\cset{P})$ such that
\[
  \Span\{\nu_d(\varphi):\varphi\in B\}
  =W_d(\cset{P}).
\]
The selected evaluation vectors are linearly independent.
In particular,
\[
  |B|=\dim_{\Q}W_d(\cset{P})
  \le \binom{n+d}{d}.
\]
The algorithm runs in polynomial time in the binary input
length.
\end{proposition}
\begin{proof}
Use the preceding algorithm to compute
$W\coloneq W_d(\cset{P})$.
Recall that $W$ is a space of vectors indexed by the monomials
in $\cset{M}_d(X)$, and
\[
  W=\Span\{\nu_d(\varphi):\varphi\in\Sol(\cset{P})\}.
\]
We will build a basis of $W$ by finding solutions
one at a time.

Start with $B\coloneq\varnothing$ and
\[
  H\coloneq
  \Span\{\nu_d(\varphi):\varphi\in B\}
  =\{\vct{0}\}.
\]

Throughout the algorithm, $H$ is the span of the solution
evaluations already collected, so $H\subseteq W$.
If $H=W$, return $B$. This also handles $W=\{\vct{0}\}$, when
the algorithm returns the empty set.

Suppose now that $H\subsetneq W$. We describe one iteration
that finds a solution whose evaluation vector lies outside $H$.

\emph{Step 1: find a polynomial that detects a missing
direction.}
By rational linear algebra, choose a coefficient vector $\vct{c}$
such that
\[
  \vct{c}\cdot \vct{h}=0\quad\text{for every }\vct{h}\in H,
  \qquad
  \vct{c}\cdot \vct{w}\ne0\quad\text{for some }\vct{w}\in W.
\]
For example, compute a basis of $H^\perp$ and select a basis
vector having nonzero dot product with some vector in the
computed basis of $W$.
Such a choice exists because $H\subsetneq W$.

Using the fixed monomial order, write $\vct{c}=(c_m)_{m\in \cset{M}_d(X)}$
and form
\[
  g\coloneq\sum_{m\in \cset{M}_d(X)}c_m m.
\]
Then $\deg g\le d$, and
\[
  g(\varphi)=\vct{c}\cdot\nu_d(\varphi)
\]
for every assignment $\varphi$.
The polynomial $g$ vanishes on every solution already in $B$,
but it is nonzero on at least one solution of $\cset{P}$.
Indeed, if it vanished on every solution, then $\vct{c}$ would be
orthogonal to their entire span $W$, contrary to its choice.

\emph{Step 2: find a solution on which $g$ is nonzero.}
Initially let $\cset{P}'\coloneq\cset{P}$.
We successively pin variables while maintaining the condition
\[
  \text{there exists }\varphi\in\Sol(\cset{P}')
  \text{ with }g(\varphi)\ne0.
\]
Step 1 establishes this condition initially.

At an unassigned variable $x$, try each value $a\in D$.
Let $\cset{P}'_{x=a}$ be the current instance with the
additional singleton constraint fixing $x$ to $a$.
Apply the previously established ideal-membership decision
algorithm to the query $g$ on this pinned instance.
Keep a value for which the answer is nonmembership:
\[
  g\notin I(\cset{P}'_{x=a}).
\]
By the finite-domain semantics \Cref{lem:semantics}, this means exactly that
$\cset{P}'_{x=a}$ has a solution on which $g$ is nonzero.
At least one value can be kept: any solution witnessing the
current condition assigns some value in $D$ to $x$.
Replace $\cset{P}'$ by the chosen pinned instance and
continue.

All calls use the fixed language $\Gamma^*$, whose singleton
expansion is again $\Gamma^*$.
The polynomial $g$ is unchanged during pinning, so every query
still has degree at most $d$.
After at most $n|D|$ calls, all variables are fixed.
The resulting assignment $\varphi$ satisfies $\cset{P}$
and has $g(\varphi)\ne0$.

\emph{Step 3: enlarge the selected span.}
Since $\vct{c}$ is orthogonal to $H$ but
\[
  \vct{c}\cdot\nu_d(\varphi)=g(\varphi)\ne0,
\]
the vector $\nu_d(\varphi)$ lies outside $H$.
Add $\varphi$ to $B$ and update $H$ to include its evaluation
vector. This increases $\dim_{\Q}H$ by one and preserves
linear independence of the selected evaluation vectors.

Repeat until $H=W$.
There are at most
\[
  \dim_{\Q}W\le |\cset{M}_d(X)|=\binom{n+d}{d}
\]
iterations. At termination, the selected evaluations form
a basis of $W$, as required.

Finally, all computations have polynomial binary complexity.
The space $W$ is computed with polynomial-size rational
coefficients by the preceding algorithm.
At each iteration, compute $H^\perp$ from the matrix of
selected actual evaluation vectors.
Its entries have bit lengths bounded in terms of the fixed
$D,d$. The determinant bounds in \Cref{sec:bit-complexity}
therefore give polynomial bit lengths for the chosen
coefficient vector $\vct{c}$ and the polynomial $g$.
Each pinned instance adds at most $n$ singleton constraints,
and each membership call has polynomial running time in
these input sizes.
For fixed $d$, both the number of iterations and the number
of calls per iteration are polynomial in the original input
length.
\end{proof}

The membership algorithm proved above tells us whether there
exists a solution $\varphi$ with $g(\varphi)\ne0$, using CSP
tests and linear algebra. During pinning, we run this algorithm
to choose each variable's value while preserving such a solution.
This gives an explicit way to find the required solution,
without assuming that a separate solution-finding algorithm
is available.

\begin{repeatthm}{thm:taylor}
If $\Gamma^*$ has a Taylor polymorphism, then
$\IMP_d(\Gamma)$ is in $\mathrm P$ for every fixed $d\ge0$. Moreover, for an instance $\cset{P}$ on $n$ variables, one can
also compute:
\begin{enumerate}[itemsep=1pt]
  \item a $\Q$-basis of the evaluation space
  $W_d(\cset{P})$;

  \item a $\Q$-vector-space basis of
  $I(\cset{P})\cap\Q[X]_{\le d}$;

  \item a set of actual solutions
  $B\subseteq\Sol(\cset{P})$ such that
  \[
    |B|\le\binom{n+d}{d},
    \qquad
    \Span\{\nu_d(\varphi):\varphi\in B\}
    =W_d(\cset{P}).
  \]
\end{enumerate}
All these computations take polynomial time in the binary
input length.
\end{repeatthm}

\begin{proof}
Write $R\coloneq\Sol(\cset{P})$.
By \Cref{thm:csp}, we can first test whether $\cset{P}$
is satisfiable. If $R=\varnothing$, every polynomial belongs
to $I(\cset{P})$ and $W_d(\cset{P})=\{\vct{0}\}$.
We return the monomial basis for
$I(\cset{P})\cap\Q[X]_{\le d}$ and take $B=\varnothing$.

Now suppose that $R\ne\varnothing$.
By \Cref{thm:cyclic}, $\Gamma^*$ has an idempotent cyclic
polymorphism of prime arity. Consequently,
\Cref{thm:local} applies to $R$: its projections onto sets
of at most $2d$ variables determine $V_d(R)$.

We compute these projections using \Cref{thm:csp}.
For each assignment on at most $2d$ variables, add the
corresponding singleton constraints and test whether it
extends to a solution. These are instances over $\Gamma^*$,
and there are polynomially many tests for fixed $D,d$.

The preceding construction turns the resulting projections
into the matrix $\mat{A}_{\cset{P}}$, with
\[
  \ker \mat{A}_{\cset{P}}=V_d(R).
\]
The rational rank test established above therefore decides
ideal membership. Applying $L_d$ to a kernel basis and
retaining independent vectors gives a basis of
$W_d(\cset{P})$. Taking its orthogonal complement and
interpreting the resulting vectors as polynomial coefficients
gives a basis of $I(\cset{P})\cap\Q[X]_{\le d}$.
The bounds in \Cref{sec:bit-complexity} establish polynomial
binary running time for these computations.

Finally, \Cref{prop:solution-basis} uses the already established
membership algorithm to find the set of actual solutions $B$,
with the stated size and running-time bounds.

The same constructions cover $n=0$ and $d=0$, since the
empty indicator block and the constant monomial are retained
throughout.
\end{proof}

\section{The Dichotomy for a General Language}
\label{sec:general-dichotomy}

Sections \ref{sec:reconstruction} and \ref{sec:taylor-algorithm} give an algorithm when the singleton expansion of the language has a Taylor polymorphism. We now consider an arbitrary language \(\Gamma\) and a fixed degree \(d\). Our goal is to characterize when degree-\(d\) ideal membership remains tractable and to prove hardness in every remaining case. We first show how endomorphisms mapping into Taylor subdomains can provide an algorithm. The subsequent subsections prove that failure of the corresponding span condition yields coNP-completeness at the same degree.

\subsection{An Algorithm Using Taylor Subdomains}
An endomorphism $e:D\to D$ preserves every constraint relation.
Hence, applying $e$ to the values of a solution $\varphi$ produces
another solution:
\[
  (e\circ\varphi)(x)=e(\varphi(x)).
\]
If $e(D)$ is contained in a Taylor subdomain $A_e$, this transformed
solution takes values in a domain where the algorithm of \Cref{sec:taylor-algorithm}
applies. Such endomorphisms are called \emph{covered}; write
$\cset{E}$ for their set.

We want to determine whether a polynomial vanishes on all original
solutions by checking it on solutions taking values in these Taylor
subdomains. To justify this, we will express its value at any original
solution as a fixed linear combination of its values at the
transformed solutions.

The required coefficients come from the finite span condition.
Introduce a formal variable $z_a$ for each domain element $a\in D$, and write $Z=\{z_a:a\in D\}$. Each variable records the image of one domain element: a map $e:D\to D$ is represented by the assignment $z_a=e(a)$. Let \(\nu_d(e)\) be the vector containing the value of every monomial in \(Z\) of total degree at most \(d\), evaluated by substituting \(z_a=e(a)\). Include the monomial \(1\), whose value is always \(1\). Suppose
\begin{equation}
  \nu_d(\id_D)
  =
  \sum_{e\in\cset{E}}\lambda_e\nu_d(e),
  \qquad \lambda_e\in\Q.
  \label{eq:canonical-span}
\end{equation}
Thus the same coefficients recover the value of every
degree-at-most-$d$ polynomial in $Z$ at the identity from its values
at covered maps. The following lemma shows that these coefficients
also recover polynomial values on any number of instance variables.
Fix a Taylor subdomain $A_e\supseteq e(D)$ for each covered map.
These sets and coefficients depend only on $D,\Gamma,d$.

\begin{lemma}
\label{lem:reconstruction-any-variables}
Suppose \eqref{eq:canonical-span} holds. For every finite variable
set $X$, every assignment $\varphi:X\to D$, and every polynomial
$f_0\in\Q[X]_{\le d}$,
\begin{equation}
  f_0(\varphi)
  =
  \sum_{e\in\cset{E}}\lambda_e f_0(e\circ\varphi).
  \label{eq:instance-reconstruction}
\end{equation}
The coefficients $\lambda_e$ are those fixed in
\eqref{eq:canonical-span}; they are independent of $X$, $f_0$,
and $\varphi$.
\end{lemma}

\begin{proof}
Fix $X$, $\varphi$, and $f_0$. Replace each variable $x\in X$ in
$f_0$ by the canonical variable $z_{\varphi(x)}$, obtaining
\[
  q_\varphi(Z)
  \coloneq
  f_0\bigl((z_{\varphi(x)})_{x\in X}\bigr).
\]
Variables receiving the same value under $\varphi$ are therefore
replaced by the same canonical variable. This substitution only
identifies variables, so it does not increase total degree:
\[
  \deg q_\varphi\le \deg f_0\le d.
\]

Evaluating $q_\varphi$ at the identity substitutes $z_a=a$.
Each original variable $x$ consequently receives the value
$\varphi(x)$, giving
\[
  q_\varphi(\id_D)=f_0(\varphi).
\]
Evaluating it at a map $e$ instead substitutes $z_a=e(a)$.
Each original variable then receives $e(\varphi(x))$, giving
\[
  q_\varphi(e)=f_0(e\circ\varphi).
\]

\Cref{eq:canonical-span} holds for the evaluation of
each monomial in $Z$ of degree at most $d$. By linearity, it
therefore holds for $q_\varphi$:
\[
  q_\varphi(\id_D)
  =
  \sum_{e\in\cset{E}}\lambda_e q_\varphi(e).
\]
Substituting the two evaluation identities above yields
\eqref{eq:instance-reconstruction}.
\end{proof}

For a nonempty \(A\subseteq D\), restrict the domain of every variable to \(A\) and replace each constraint relation \(R\) by \(R\cap A^{\arity(R)}\). Denote the resulting instance by \(\cset{P}|_A\). Its solutions are exactly the original solutions taking values in \(A\):
\[
\Sol(\cset{P}|_A)=\Sol(\cset{P})\cap A^X.
\]
The values in \(A\) retain their original rational labels, and the polynomial is unchanged. Thus \(W_d(\cset{P}|_A)\) and \(W_d(\cset{P})\) lie in the same vector space, with coordinates indexed by the monomials of degree at most \(d\) in \(X\).

\begin{proposition}
\label{prop:covered-algorithm} 
Suppose $\nu_d(\id_D)
=
\sum_{e\in\cset{E}}\lambda_e\nu_d(e),$
and choose a Taylor subdomain \(A_e\supseteq e(D)\) for each \(e\in\cset{E}\). Then
\begin{equation}
\label{eq:covered-algorithm}
W_d(\cset{P})
=
\sum_{e\in\cset{E}}W_d(\cset{P}|_{A_e}).
\end{equation}
Consequently, a polynomial \(f\) of degree at most \(d\) vanishes on every solution of \(\cset{P}\) if and only if it vanishes on every solution of each restricted instance \(\cset{P}|_{A_e}\).

For fixed \(D,\Gamma,d\), one can decide this condition in polynomial binary time. One can also compute bases of \(W_d(\cset{P})\) and \(I(\cset{P})\cap\Q[X]_{\le d}\), and at most \(\binom{n+d}{d}\) solutions whose evaluation vectors span \(W_d(\cset{P})\).
\end{proposition}

\begin{proof}
Every solution of a restricted instance is a solution of \(\cset{P}\). Hence
\[
    \sum_{e\in\cset{E}}W_d(\cset{P}|_{A_e})
\subseteq W_d(\cset{P}).
\]
For the reverse inclusion, fix a solution \(\varphi\) of \(\cset{P}\). Each endomorphism \(e\) preserves the constraints, so \(e\circ\varphi\) is another solution. Its values lie in \(e(D)\subseteq A_e\), making it a solution of \(\cset{P}|_{A_e}\). \Cref{lem:reconstruction-any-variables}, applied to each monomial coordinate, gives
\[
\nu_d(\varphi)
=
\sum_{e\in\cset{E}}\lambda_e\nu_d(e\circ\varphi).
\]
The right-hand side belongs to the sum of the restricted evaluation spaces. Since the vectors \(\nu_d(\varphi)\), over all original solutions,
span \(W_d(\cset{P})\), this proves the reverse inclusion $W_d(\cset{P})\subseteq  \sum_{e\in\cset{E}}W_d(\cset{P}|_{A_e})
$ and hence \eqref{eq:covered-algorithm}.

The algorithm now follows directly. Each induced language \((\Gamma|_{A_e})^*\) has a Taylor polymorphism, so the algorithm of \Cref{sec:taylor-algorithm} decides whether the unchanged polynomial \(f\) vanishes on \(\Sol(\cset{P}|_{A_e})\). Run this test for every \(e\in\cset{E}\), and accept precisely when every test accepts. \Cref{eq:covered-algorithm} proves correctness.
To compute the additional outputs, obtain a basis of each restricted evaluation space and extract a basis from their union. By \eqref{eq:covered-algorithm}, this gives a basis of \(W_d(\cset{P})\). Its orthogonal complement consists exactly of the coefficient vectors of the degree-at-most-\(d\) polynomials in \(I(\cset{P})\).
Likewise, obtain spanning sets of actual solutions from the restricted instances. Every collected assignment is an original solution. Retain assignments whose evaluation vectors are linearly independent; the resulting vectors span \(W_d(\cset{P})\), and their number is at most its ambient dimension \(\binom{n+d}{d}\).
There are only constantly many restricted instances for fixed \(D,\Gamma,d\). \Cref{sec:taylor-algorithm} supplies polynomial binary complexity for each call, and the remaining computations are rational linear algebra of polynomial size. These calls use the fixed induced languages \(\Gamma|_{A_e}\); expressing membership in \(A_e\) using constraints of \(\Gamma\) is unnecessary.
\end{proof}

\subsection{A Hard Source with Restricted Singleton Pins}
\label{sec:partial-pins}
We now prepare the source problem for the hardness reduction. Singleton constraints added to the source must eventually be simulated using only relations from \(\Gamma\). The recovery argument in the next subsection will restore pinned values on a chosen subset \(B\subseteq D\). We therefore need a source problem that remains NP-complete when its additional singleton constraints name only values in \(B\).
Define
\[
\Gamma^B\coloneq \Gamma\cup\{\{b\}:b\in B\}.
\]
When \(B=D\), we recover the full singleton expansion \(\Gamma^*\); here we also need to allow proper subsets \(B\subsetneq D\). This language still has domain \(D\); unpinned variables range over \(D\), subject to the instance’s constraints. Any singleton relations already belonging to \(\Gamma\) remain available.

We will prove hardness whenever \(B\) is contained in no Taylor subdomain. The first step is to pass to a core without losing the values in \(B\). Recall that a finite structure is a core if every endomorphism is injective. Every such endomorphism is then an automorphism, so it has a relation-preserving inverse.

\begin{lemma}[A core retaining the pinned values] 
\label{lem:pinned-core}
For every \(B\subseteq D\), there are a nonempty \(A\subseteq D\) containing \(B\) and a relation-preserving map $r:D\to A$ that fixes \(A\) pointwise, such that the induced structure \(\Gamma^B|_A\) is a core.
\end{lemma}
\begin{proof} Choose an endomorphism \(t\) of \(\Gamma^B\) with minimum image size, and set \(A=t(D)\). Preservation of each singleton \(\{b\}\), \(b\in B\), gives \(t(b)=b\), so \(B\subseteq A\).
The restriction \(t|_A\) is injective; otherwise \(t^2\) would have smaller image than \(t\). It is therefore an automorphism of the induced structure on \(A\). Consequently, $r\coloneq (t|_A)^{-1}\circ t$ preserves the relations, has image \(A\), and fixes every element of \(A\).
If the induced structure admitted a noninjective endomorphism \(u\), then \(u\circ r\), viewed as a map into \(D\), would be an endomorphism of \(\Gamma^B\) with image smaller than \(A\). This contradicts the choice of \(t\).
\end{proof}

Applying \(r\) to any solution over \(D\) produces a solution over \(A\) without changing its pinned values. Conversely, every solution of the induced instance on \(A\) is valid on \(D\). Thus passing to this core preserves satisfiability. The retained domain \(A\) may be larger than \(B\): the lemma preserves all pinned values while removing whatever redundancy the relations permit.

\begin{lemma}[Hardness with restricted singleton pins]
\label{lem:hard-source}
    Suppose \(B\subseteq D\) is contained in no Taylor subdomain. Then \(\CSP(\Gamma^B)\) is NP-complete. In particular, this holds for \(B=e(D)\) whenever \(e\) is not covered.
\end{lemma} 
\begin{proof}
    Let \(A,r\) be supplied by \Cref{lem:pinned-core} and put $K\coloneq \Gamma^B|_A$. Since \(B\subseteq A\), the hypothesis implies that $K^*=(\Gamma|_A)^*$ has no Taylor polymorphism, up to duplicate relation names. Since \(K^*\) contains every singleton relation on \(A\) and has no Taylor polymorphism, the finite CSP dichotomy theorem implies that \(\CSP(K^*)\) is NP-complete. We establish
    \[
    \CSP(K^*)\le_m^p\CSP(K)\le_m^p\CSP(\Gamma^B).
    \]
For the first reduction, introduce variables \(y_a\), one for each \(a\in A\). For every relation \(R\) of \(K\), impose
\[
R(y_{a_1},\ldots,y_{a_s})
\qquad\text{for every }(a_1,\ldots,a_s)\in R.
\]
These constraints require the map \(a\mapsto y_a\) to preserve every relation of \(K\). Because \(K\) is a core, every satisfying assignment to these variables represents an automorphism \(\alpha\) of \(K\).

In a source instance, replace every variable pinned to \(a\) by \(y_a\) and delete its singleton constraints. A source solution extends to the resulting instance by assigning \(y_a=a\). Conversely, a target solution determines an automorphism \(\alpha\); applying \(\alpha^{-1}\) to all assigned values restores every source pin and preserves all constraints.

If a variable has conflicting pins to distinct values \(a,b\), output the fixed constraints above with \(y_a\) and \(y_b\) identified. This instance is unsatisfiable because a core admits no noninjective endomorphism.

For the second reduction, replace each induced relation in a \(K\)-instance by its original relation from \(\Gamma^B\), keeping the scopes. An \(A\)-valued solution remains valid on \(D\). Conversely, applying \(r\) to any \(D\)-valued solution produces a solution of the induced instance on \(A\).

Both reductions have polynomial size because the structures are fixed. Membership in NP is immediate. Finally, a noncovered endomorphism has image contained in no Taylor subdomain, so the stated special case follows.
\end{proof}

\subsection{Hardness without Increasing the Degree}
We now prove coNP-hardness when the span condition fails. To apply \Cref{lem:hard-source}, we need a pin set \(B\) contained in no Taylor subdomain. We will choose \(B\) together with a target query of degree at most \(d\), so that every target solution with nonzero query value permits recovery of the added source pins. The reduction will use only relations from \(\Gamma\) and preserve the prescribed degree.

To remove the added pins from a \(\Gamma^B\)-instance, we replace each variable pinned to \(b\in B\) by a canonical variable \(z_b\). Additional constraints ensure that the values assigned to these variables describe an endomorphism \(h\) of \(\Gamma\), but they need not assign \(z_b=b\). We therefore need an endomorphism \(k\) restoring the values in \(B\):
\[
k(h(b))=b\qquad(b\in B).
\]

Let \(M=\End(\Gamma)\). For \(e\in M\), define
\[
Me\coloneq \{u\circ e:u\in M\},
\]
the set of maps obtainable from \(e\) by postcomposition, called its principal left ideal. The next lemma shows that minimizing its cardinality among maps with nonzero value under a function \(F\) ensures that every postcomposition retaining a nonzero \(F\)-value permits a return to \(e\).

\begin{lemma}
\label{lem:recovery}
    Let \(F:M\to\Q\) be nonzero somewhere. Choose \(e\in M\) with \(F(e)\ne0\) minimizing \(|Me|\). For every \(h\in M\) with \(F(h\circ e)\ne0\), there exists \(k\in M\) such that
\[
k\circ h\circ e=e.
\]
Consequently, \(k\circ h\) fixes \(e(D)\) pointwise.
\end{lemma}
\begin{proof}
Every map obtainable from \(h\circ e\) is also obtainable from \(e\), so
\[
M(h\circ e)\subseteq Me.
\]
Since \(F(h\circ e)\ne0\), minimality gives
\[
|M(h\circ e)|\ge |Me|.
\]
The finite sets are therefore equal. The identity belongs to \(M\), so \(e\in Me\). Hence there is a \(k\in M\) with \(e=k\circ h\circ e\). For \(b=e(a)\in e(D)\), this identity gives \(k(h(b))=b\).
\end{proof}

Suppose now that that span condition fails: 
\[
\nu_d(\id_D)\notin U_d.
\]
Rational linear separation gives a fixed polynomial \(F\in\Q[Z]_{\le d}\). For a map \(u:D\to D\), write
\[
F(u)\coloneq F\bigl((u(a))_{a\in D}\bigr);
\]
that is, evaluate \(F\) by assigning \(z_a=u(a)\). The separating polynomial satisfies
\[
F(\id_D)=1,
\qquad
F(u)=0\quad(u\in\cset{E}).
\]

Apply \Cref{lem:recovery} to the values of this polynomial on \(M\), and choose \(e\) accordingly. Since \(F(e)\ne0\), the map \(e\) is not covered. Thus
\[
B\coloneq e(D)
\]
is contained in no Taylor subdomain, and \Cref{lem:hard-source} makes \(\CSP(\Gamma^B)\) NP-complete.
Define the target query by
\[
G(Z)\coloneq F\bigl((z_{e(a)})_{a\in D}\bigr).
\]
This substitution only identifies variables, so \(\deg G\le d\). Its purpose is the identity
\[
G(h)=F(h\circ e).
\]
Hence a nonzero value of \(G\) supplies precisely the hypothesis needed to recover the source pins.
\begin{proposition}[Degree-preserving hardness reduction]
\label{prop:hardness}
Suppose \(\nu_d(\id_D)\notin U_d\), and let \(B=e(D)\) be chosen as above. Then the complement of \(\CSP(\Gamma^B)\) reduces in polynomial time to \(\IMP_d(\Gamma)\).
\end{proposition}
\begin{proof}
Given a \(\Gamma^B\)-instance \(\cset{P}\), treat every singleton constraint naming a value in \(B\) as a pin. If one variable has conflicting pins to distinct values in \(B\), output the zero polynomial on a single unconstrained variable. This is a membership YES-instance, as required for an unsatisfiable source.

For the remaining instances, we construct a \(\Gamma\)-instance \(\cset{Q}\) such that
\[
\cset{P}\text{ is satisfiable}
\iff
\exists\psi\in\Sol(\cset{Q})\text{ with }G(\psi)\ne0.
\]
Introduce fresh variables \(z_a\) for every \(a\in D\). For every relation \(R\in\Gamma\), impose
\[
R(z_{a_1},\ldots,z_{a_r})
\qquad
\text{for every }(a_1,\ldots,a_r)\in R.
\]
These constraints require the map \(a\mapsto z_a\) to preserve every relation of \(\Gamma\).
Replace each source variable pinned to \(b\in B\) by \(z_b\) in its remaining constraints, and delete the processed pins. Keep every other constraint, including singleton constraints already in \(\Gamma\) naming values outside \(B\). The target variable list includes all \(z_a\), even those absent from the displayed constraints. Output \((G,\cset{Q})\).
If \(\cset{P}\) has a solution, retain its values on unpinned variables and assign \(z_a=a\). This satisfies \(\cset{Q}\), and
\[
G(\id_D)=F(e)\ne0.
\]
Conversely, suppose \(\psi\in\Sol(\cset{Q})\) satisfies \(G(\psi)\ne0\). Set
\[
h(a)\coloneq \psi(z_a).
\]
The canonical constraints make \(h\) an endomorphism of \(\Gamma\). Moreover,
\[
F(h\circ e)=G(\psi)\ne0.
\]
\Cref{lem:recovery} therefore supplies an endomorphism \(k\) with
\[
k(h(b))=b\qquad(b\in B).
\]
Apply \(k\) to the values assigned by \(\psi\). Every translated constraint remains satisfied because \(k\) preserves \(\Gamma\). Each source variable replaced by \(z_b\) now receives
\[
k(\psi(z_b))=k(h(b))=b,
\]
so all processed source pins are restored. This yields a solution of \(\cset{P}\).
Taking complements proves
\[
\cset{P}\text{ is unsatisfiable}
\iff
G\in I(\cset{Q}).
\]
Together with the conflicting-pin case, this establishes the reduction. The polynomial \(G\) and the canonical constraints depend only on the fixed data \(D,\Gamma,d\). The remaining construction copies constraints and identifies variables, so it takes polynomial time. The target query has degree at most \(d\).
\end{proof}

The correcting map \(k\) is needed only to prove the reverse implication; the reduction does not have to compute it.

\subsection{Completing the Classification}

The preceding results establish both directions of the same span
criterion. We now combine them and show that the criterion can be
decided from the finite data \(D,\Gamma,d\).

\begin{repeatthm}{thm:dichotomy}
For every fixed nonempty finite rational domain \(D\), finite language
\(\Gamma\), and integer \(d\ge 0\), the following hold:
\begin{enumerate}[itemsep=1pt]
    \item If \(\nu_d(\id_D)\in U_d\), then
    \(\IMP_d(\Gamma)\) is in \(\mathrm P\).
    \item If \(\nu_d(\id_D)\notin U_d\), then
    \(\IMP_d(\Gamma)\) is coNP-complete under polynomial-time many-one reductions..
\end{enumerate}
In the first case, given a \(\Gamma\)-instance \(\cset{P}\) on
\(n\) variables, one can compute bases of \(W_d(\cset{P})\) and
\(I(\cset{P})\cap\Q[X]_{\le d}\), together with at most
\(\binom{n+d}{d}\) solutions whose evaluation vectors span
\(W_d(\cset{P})\). These computations have polynomial binary
complexity. The span condition is decidable from \(D,\Gamma,d\).
\end{repeatthm}

\begin{proof}
If \(\nu_d(\id_D)\in U_d\), then
\Cref{prop:covered-algorithm} supplies the algorithm and all the stated
outputs.

If \(\nu_d(\id_D)\notin U_d\), the preceding hardness reduction
chooses a set \(B\) for which \(\CSP(\Gamma^B)\) is NP-complete by
\Cref{lem:hard-source}, and reduces its complement to
\(\IMP_d(\Gamma)\) without increasing the degree.
Thus \(\IMP_d(\Gamma)\) is coNP-hard.
Together with membership in coNP, this proves
coNP-completeness.

It remains to show that the span condition is decidable.
We perform the following finite computations.

\begin{enumerate}
    \item \emph{Compute the endomorphisms.}
    Enumerate all maps \(e:D\to D\) and retain those preserving every
    relation of \(\Gamma\). This computes \(M=\End(\Gamma)\).

    \item \emph{Identify the Taylor subdomains and covered maps.}
    Fix a prime \(p>|D|\). For each nonempty \(A\subseteq D\),
    enumerate all operations \(t:A^p\to A\) and test whether \(t\)
    is idempotent, cyclic, and preserves every relation of
    \(\Gamma|_A\).

    This test succeeds exactly when \((\Gamma|_A)^*\) has a Taylor
    polymorphism. Indeed, if it has one, \Cref{thm:cyclic} supplies
    an idempotent cyclic polymorphism of arity \(p\), since
    \(p>|D|\ge |A|\). Conversely, an idempotent cyclic operation
    is Taylor and preserves every singleton relation.

    Having identified these subdomains, retain precisely the maps
    \(e\in M\) for which \(e(D)\subseteq A\) for at least one
    accepted set \(A\). This computes \(\cset{E}\).

    \item \emph{Test the rational span condition.}
    Form the rational matrix \(\mat{C}_d\) whose columns are
    \(\nu_d(e)\), \(e\in\cset{E}\). Then
    \[
        \nu_d(\id_D)\in U_d
        \quad\Longleftrightarrow\quad
        \mat{C}_d\vct{\lambda}=\nu_d(\id_D)
        \text{ has a rational solution}.
    \]
    Exact rational elimination decides this system. If it is
    consistent, it supplies the reconstruction coefficients
    \(\lambda_e\). Otherwise, rational linear separation supplies
    a polynomial \(F\in\Q[Z]_{\le d}\) satisfying
    \[
        F(\id_D)=1,
        \qquad
        F(e)=0\quad(e\in\cset{E}),
    \]
    as required by the hardness construction.
\end{enumerate}

Every search above is finite. These computations depend only on
the fixed parameters \(D,\Gamma,d\), and are independent of the
input instance. They therefore constitute preprocessing for the
classification; no polynomial preprocessing bound is claimed when
\(D,\Gamma\), or \(d\) varies.

The argument also includes \(d=0\): the constant monomial remains
among the coordinates, and the hardness construction permits
constant polynomials \(F\) and \(G\).
\end{proof}

At degree zero, \(\nu_0(e)=1\) for every map \(e\). Hence the span
condition holds exactly when \(\cset{E}\ne\varnothing\).
A nonzero constant belongs to \(I(\cset{P})\) exactly when
\(\cset{P}\) is unsatisfiable, while the zero polynomial always
belongs to the ideal. Thus the degree-zero case agrees with the
ordinary CSP classification. At higher degrees, the criterion asks
whether the same covered maps continue to reproduce all monomial
evaluations through degree \(d\).

\section{Degree Thresholds and Examples}
\label{sec:threshold-examples}

We now prove \Cref{cor:threshold} and exhibit the possible separation between finding a solution and testing a low-degree identity.

\subsection{An Upper Bound on the Degree Threshold}
\label{sec:UpperBoundDegree}

We first show that increasing the degree can only make the span
condition more restrictive. Suppose that, for some $d\ge1$, the span condition holds:
\[
  \nu_d(\id_D)
  = \sum_{e\in\cset{E}}\lambda_e\nu_d(e).
\]
Keeping only the coordinates indexed by monomials of degree at most
$d-1$ gives the same equality at degree $d-1$, with the same
coefficients. Thus, once the span condition fails, it fails at every
higher degree.
Recall that $\kappa(\Gamma)$ is the first degree at which the condition
fails, with $\kappa(\Gamma)=\infty$ if it never fails.
By \Cref{thm:dichotomy}, $\IMP_d(\Gamma)$ is in $\mathrm P$ for
$d<\kappa(\Gamma)$ and is coNP-complete for
$d\ge\kappa(\Gamma)$ when $\kappa(\Gamma)$ is finite.

If $\Gamma^*$ is Taylor, the identity endomorphism is covered by
$D$ itself. Hence the span condition holds at every degree, and
$\kappa(\Gamma)=\infty$.

Now suppose that $\Gamma^*$ is not Taylor. We will exhibit a
polynomial that vanishes on every covered endomorphism but is
nonzero at the identity. First observe that every covered
endomorphism is noninjective. Indeed, an injective map
$e:D\to D$ would satisfy $e(D)=D$. Any Taylor covering set
containing $e(D)$ would therefore have to be $D$ itself,
contradicting the assumption on $\Gamma^*$.

Order $D$ by its rational labels and consider the Vandermonde
polynomial
\[
  \Delta(Z)\coloneq
  \prod_{\substack{a,b\in D\\a<b}}(z_b-z_a).
\]
It has degree $m\coloneq \binom{|D|}{2}$. For every noninjective map $e$,
two image values coincide, so one factor in
\[
  \Delta(e)=\prod_{a<b}\bigl(e(b)-e(a)\bigr)
\]
is zero. Thus $\Delta(e)=0$ for every covered endomorphism,
whereas
\[
  \Delta(\id_D)=\prod_{a<b}(b-a)\ne0.
\]

If the span condition held at degree $m$, the corresponding
coefficients would reproduce the evaluation of every polynomial
of degree at most $m$, including $\Delta$. This would give
\[
  0\ne\Delta(\id_D)
  =\sum_{e\in\cset{E}}\lambda_e\Delta(e)
  =0,
\]
a contradiction. Therefore $\kappa(\Gamma)\le m$. Together
with the Taylor case, this proves
\[
  \kappa(\Gamma)=\infty
  \quad\Longleftrightarrow\quad
  \Gamma^*\text{ is Taylor},
\]
as asserted in \Cref{cor:threshold}.

By \Cref{thm:dichotomy}, this argument gives coNP-completeness
at degree $\binom{|D|}{2}$ and above. The degree-preserving
reduction in Section~5 establishes hardness from the first
failing degree $\kappa(\Gamma)$, which may be smaller.

\subsection{Every Positive Threshold Occurs}

\begin{theorem}
\label{thm:prescribed-thresholds}
For every integer $k\ge1$, there is a finite language $\Gamma_k$ on $D\coloneq\{0,\ldots,k\}$ such that every instance of $\CSP(\Gamma_k)$ is satisfiable and $\kappa(\Gamma_k)=k$. Consequently, $\IMP_d(\Gamma_k)$ is in $\mathrm P$ for $d<k$ and coNP-complete for $d\ge k$.
\end{theorem}

\begin{proof}
We construct a language in which every instance has the all-zero
solution, but Boolean clauses can be imposed when a prescribed
tuple of values is present. Fix $k\ge1$ and let
$D\coloneq \{0,\ldots,k\}$.

Include the unary relation $\{0,i\}$ for each $1\le i\le k$.
These relations all permit zero. They also control the
endomorphisms: preservation of $\{0,i\}$ requires each positive
value $i$ to be mapped either to itself or to zero.

For each $b\in\{0,1\}^3$, include the relation
\[
  R_b\coloneq
  \bigl\{
    (s_1,\ldots,s_k,x,y,z)\in D^{k+3}:
    (s_1,\ldots,s_k)\ne(1,\ldots,k)
    \ \text{or}\
    (x,y,z)\in\{0,1\}^3\setminus\{b\}
  \bigr\}.
\]
Set
\[
  \Gamma_k\coloneq
  \{\{0,i\}:1\le i\le k\}
  \cup
  \{R_b:b\in\{0,1\}^3\}.
\]

The first $k$ positions form a \emph{guard}, which is active
exactly when they take the ordered values $(1,\ldots,k)$.
An inactive guard permits arbitrary values in $D$ in the last
three positions. An active guard requires those values to be
Boolean and excludes exactly the triple $b$; it therefore
imposes the Boolean clause whose unique falsifying assignment
is $b$.

Every unary relation contains zero, and the all-zero tuple has
an inactive guard in every $R_b$. Hence the all-zero assignment
satisfies every instance of $\CSP(\Gamma_k)$. Moreover, on any
induced domain missing a positive value, no guard can be active,
so every $R_b$ becomes universal. This observation will provide
the Taylor covering domains used below.

We first determine the endomorphisms of $\Gamma_k$. Every
endomorphism $e$ fixes zero. For $k\ge2$, preservation of the
unary relations gives
\[
  e(0)\in\bigcap_{i=1}^{k}\{0,i\}=\{0\}.
\]
For $k=1$, consider the four-ary relation $R_{(1,1,1)}$.
It contains $(0,0,0,0)$ but not $(1,1,1,1)$, so preservation
of this relation again forces $e(0)=0$. Moreover, preservation
of $\{0,i\}$ gives
\[
  e(i)\in\{0,i\}
  \qquad (1\le i\le k).
\]

Thus every endomorphism keeps some positive values and sends
the others to zero. For $A\subseteq\{1,\ldots,k\}$, let $e_A$
fix every element of $A\cup\{0\}$ and send every other value
to zero. Every endomorphism must therefore be one of the
maps $e_A$.

Conversely, every $e_A$ preserves $\Gamma_k$. This is immediate
when $A=\{1,\ldots,k\}$, since $e_A$ is the identity.
If $A$ is proper, choose $j\notin A$. No value is mapped to $j$,
so every image tuple has an inactive guard and belongs to
every $R_b$. Each unary relation $\{0,i\}$ is also preserved.
Hence the endomorphisms are exactly the maps $e_A$.

We next show that every proper $e_A$ is covered. Set
$B\coloneq e_A(D)=A\cup\{0\}$. Since $B$ omits a required guard value,
\[
  R_b|_B=B^{k+3}
  \qquad\text{for every }b\in\{0,1\}^3.
\]
The binary minimum operation on $B$, in the inherited order,
preserves these universal relations. It also preserves every
restricted unary relation and every singleton pin, since its
output is one of its inputs. As a semilattice operation,
minimum is Taylor. Therefore $(\Gamma_k|_B)^*$ is Taylor,
and $B$ is a Taylor covering domain for $e_A$.

We next show that $\Gamma_k^*$ has no Taylor polymorphism.
Write $B\coloneq \{0,1\}$. Using singleton pins to fix the guard of
$R_b$ to $(1,\ldots,k)$ defines the Boolean relation
\[
  C_b=B^3\setminus\{b\}.
\]
These relations represent all Boolean clauses with three
literals: each excludes the unique falsifying assignment
specified by $b$.

Every Boolean relation has a primitive-positive definition
using these clause relations and the unary relation $B$.
Indeed, for each excluded tuple, introduce a clause that
is false exactly at that tuple, and conjoin these clauses.
Short clauses can be padded by repeating literals. Longer
clauses can be shortened using Boolean auxiliary variables:
for $m>3$,
\[
  \ell_1\vee\cdots\vee\ell_m
  \quad\Longleftrightarrow\quad
  \exists y\in B\:
  \bigl[
    (\ell_1\vee\ell_2\vee y)
    \land
    (\neg y\vee\ell_3\vee\cdots\vee\ell_m)
  \bigr].
\]
Repeating this step leaves only ternary clauses. All free
and auxiliary variables are constrained to $B$ using the
available unary relation.

Polymorphisms preserve primitive-positive definitions:
apply the operation coordinatewise to witnesses as well
as to the free variables. Consequently, the restriction
to $B$ of every polymorphism of $\Gamma_k^*$ preserves
every Boolean relation.

We claim that any operation $q:B^r\to B$ preserving every
Boolean relation must be a projection. Index coordinates
by the inputs $a\in B^r$, and let
\[
  \vct{p}_j\coloneq (a_j)_{a\in B^r},
  \qquad
  T\coloneq \{\vct{p}_1,\ldots,\vct{p}_r\}\subseteq B^{2^r}.
\]
Thus $\vct{p}_j$ is the truth table of the $j$th projection.
Applying $q$ coordinatewise gives
\[
  q(\vct{p}_1,\ldots,\vct{p}_r)=(q(a))_{a\in B^r},
\]
the truth table of $q$. Since $q$ preserves $T$, this table
equals $\vct{p}_j$ for some fixed $j$. Hence $q(a)=a_j$ for every
$a\in B^r$, proving the claim.

A Taylor polymorphism of $\Gamma_k^*$ would restrict to a
Taylor operation on $B$, since $B$ is preserved and the
Taylor identities remain valid on this subset. But this
restriction must be a projection, which cannot satisfy
the Taylor identity for its selected coordinate.
Therefore $\Gamma_k^*$ has no Taylor polymorphism.
The identity endomorphism is consequently not covered,
so the covered endomorphisms are exactly the proper
keep-or-erase maps $e_A$.

It remains to determine $\kappa(\Gamma_k)$. Recall that the
canonical variables are $Z=\{z_0,\ldots,z_k\}$; evaluating
at $e_A$ means substituting $z_i=e_A(i)$.

Fix $0\le d<k$. Every monomial of total degree at most $d$
omits some variable $z_j$ with $1\le j\le k$. For each
$A$ not containing $j$, the maps $e_A$ and
$e_{A\cup\{j\}}$ give this monomial the same value, since
they differ only at $j$. Their signs in the alternating
sum are opposite, so their contributions cancel. Applying
this argument to every monomial coordinate gives
\[
  \sum_{A\subseteq\{1,\ldots,k\}}
    (-1)^{k-|A|}\nu_d(e_A)=\vct{0}.
\]
This includes the constant coordinate. Since
$e_{\{1,\ldots,k\}}=\id_D$, isolating its term yields
\[
  \nu_d(\id_D)=
  \sum_{A\subsetneq\{1,\ldots,k\}}
    (-1)^{k-|A|+1}\nu_d(e_A).
\]
Every map on the right is covered. Thus the span condition
holds at every degree $d<k$.

At degree $k$, the monomial $z_1\cdots z_k$ prevents such
a representation. It vanishes at every proper $e_A$,
because that map sends at least one positive value to zero,
whereas its value at the identity is $k!\ne0$.
Consequently, every vector in $U_k$ has zero in the
coordinate indexed by this monomial, while $\nu_k(\id_D)$
does not. Hence $\nu_k(\id_D)\notin U_k$.

Therefore $\kappa(\Gamma_k)=k$. By
\Cref{thm:dichotomy} and the monotonicity established in
\Cref{sec:UpperBoundDegree}, $\IMP_d(\Gamma_k)$ is in $\mathrm P$ for
$d<k$ and is coNP-complete for $d\ge k$.

\end{proof}

The threshold also admits a direct algorithmic explanation.
For $d<k$, we can test ideal membership by evaluating the query
on assignments with at most $d$ nonzero coordinates.

Fix a $\Gamma_k$-instance $\cset{P}$ on $X$, and let
$f_0\in\Q[X]$ have degree at most $d<k$. For each
$x\in X$, let $E_x$ be the intersection of the unary relations
imposed on $x$, taking $E_x=D$ if there are none. Every $E_x$
contains zero. An assignment in $\prod_xE_x$ with fewer than
$k$ nonzero coordinates satisfies every constraint: it respects
the unary relations, and no guard can be active. Indeed,
an active guard requires $k$ distinct variables carrying
the distinct values $1,\ldots,k$. Repeated variables in a
constraint do not create an exception.

We show that the sparse evaluations determine whether $f_0$
vanishes on every solution. Group its terms by their monomial
supports:
\[
  f_0=\sum_{\substack{S\subseteq X\\|S|\le d}}g_S,
\]
where $g_S$ consists of the terms whose monomials use exactly
the variables in $S$. For $\varphi\in\prod_xE_x$ and
$T\subseteq X$, let $\varphi_T$ agree with $\varphi$ on $T$
and be zero elsewhere. Then
\[
  g_S(\varphi)=
  \sum_{T\subseteq S}
    (-1)^{|S|-|T|}f_0(\varphi_T).
\]
Monomials using a variable outside $S$ vanish in this sum.
Those using a proper subset of $S$ cancel in pairs, leaving
exactly the terms with support $S$. This includes
$S=\varnothing$, which extracts the constant term.

Suppose $f_0$ vanishes on every assignment in $\prod_xE_x$
with at most $d$ nonzero coordinates. For $|S|\le d$, every
$\varphi_T$ in the formula above is such an assignment.
Hence every $g_S(\varphi)$ is zero, and $f_0$ vanishes on
the entire product, including every solution. Conversely,
every tested assignment is a solution. Thus
$f_0\in I(\cset{P})$ exactly when all these sparse
evaluations are zero.

Writing $n=|X|$, there are at most
\[
  \sum_{j=0}^{\min(d,n)}\binom nj k^j
\]
assignments to test. Enumerating them and evaluating $f_0$
gives polynomial binary running time for fixed $k$ and $d$.

For hardness at degree $k$, let $\Phi$ be a Boolean
3-CNF formula. Introduce fresh guard variables
$s_1,\ldots,s_k$, shared by all clause constraints, and impose
$s_i\in\{0,i\}$ for each $i$. Restrict every formula variable
to $\{0,1\}$. Replace each clause on variables $x,y,z$,
with falsifying triple $b$, by
\[
  R_b(s_1,\ldots,s_k,x,y,z),
\]
and denote the resulting instance by $\cset{P}_\Phi$.
Use the degree-$k$ query
\[
  f_0\coloneq \prod_{i=1}^{k}s_i.
\]

A satisfying assignment of $\Phi$ extends to a solution of
$\cset{P}_\Phi$ by setting $s_i=i$ for every $i$; the query
then has value $k!\ne0$. Conversely, any solution with
$f_0\ne0$ must have $s_i=i$ for every $i$. All guards are
therefore active, so the Boolean variables satisfy every
clause of $\Phi$. Consequently,
\[
  \Phi\text{ is unsatisfiable}
  \quad\Longleftrightarrow\quad
  f_0\in I(\cset{P}_\Phi).
\]
This is a polynomial-time reduction from 3UNSAT to
$\IMP_k(\Gamma_k)$. Together with membership in coNP, it
proves coNP-completeness. The same reduction applies to
every degree bound $d\ge k$.

Every constructed instance still has the all-zero solution,
on which the query vanishes. Taking $k=1$ therefore gives
trivial CSP satisfiability and coNP-complete degree-one
ideal membership.

\section{Computing Truncated Gr\"obner Bases}
\label{sec:truncated-groebner}

The tractable case of \Cref{thm:dichotomy} computes all
degree-at-most-$d$ identities as a rational vector space.
We now convert this output into the degree-$d$ truncation of a
reduced Gr\"obner basis. The conversion uses rational row reduction
and monomial divisibility, without increasing the degree.

\citet{moller1982construction} gave an algorithm for computing
a Gr\"obner basis of the vanishing ideal of an explicitly given
finite point set. In our setting, the solution set is specified
implicitly by a CSP instance. Our algorithms compute its
degree-at-most-$d$ vanishing space without enumerating all
solutions. From a basis of this space, we obtain a truncated
Gr\"obner basis by a direct conversion within the
coefficient-search framework of \citet{bulatov2022complexity};
see Algorithm~1 and Theorem~6.9 in their arXiv full version.
We give a self-contained proof of this conversion below.

We recall the relevant definitions, following \cite{cox}.
Fix a variable ordering $x_1\succ\cdots\succ x_n$ and
the corresponding graded lexicographic (grlex) order
$\prec$, which first compares total degrees and then
breaks ties lexicographically.
For a nonzero polynomial $f$, its \emph{leading monomial}
$\operatorname{LM}_{\prec}(f)$ is the largest monomial
appearing in $f$ with nonzero coefficient.
Its coefficient is the \emph{leading coefficient};
$f$ is \emph{monic} when this coefficient equals one.

The \emph{initial ideal} of an ideal $I\subseteq\Q[X]$ is
\[
  \operatorname{in}_{\prec}(I)
  \coloneq
  \langle
    \operatorname{LM}_{\prec}(f)
    : 0\ne f\in I
  \rangle.
\]
A monomial outside this initial ideal is called
\emph{standard}.
A finite set $\cset{G}\subseteq I\setminus\{0\}$ is a
\emph{Gr\"obner basis} of $I$ if
\[
  \operatorname{in}_{\prec}(I)
  =
  \langle
    \operatorname{LM}_{\prec}(g)
    : g\in\cset{G}
  \rangle.
\]
Equivalently, the leading monomial of every nonzero
polynomial in $I$ is divisible by the leading monomial
of some element of $\cset{G}$.
The basis is \emph{reduced} if every element is monic
and no monomial of one basis polynomial is divisible
by the leading monomial of another.
For a fixed monomial order, the reduced Gr\"obner basis
is unique; we denote it by $\cset{G}(I)$.

Gr\"obner bases support ideal membership testing by
polynomial division. Division by $\cset{G}(I)$ produces
a unique fully reduced remainder $r$, supported on
standard monomials, and
\[
  f_0\in I
  \quad\Longleftrightarrow\quad
  r=0.
\]
Since grlex respects total degree, division never
increases the degree of the polynomial being reduced.
Consequently, for a query $f_0\in\Q[X]_{\le d}$,
only basis polynomials of degree at most $d$ can be used.
Define
\[
  \cset{G}_{\le d}(I)
  \coloneq
  \{g\in\cset{G}(I):\deg g\le d\}.
\]
This \emph{degree-$d$ truncation} therefore suffices to
compute the normal form and decide membership for
every degree-at-most-$d$ query, without constructing
the full Gr\"obner basis.
When the remainder is zero, division also yields
\[
  f_0
  =
  \sum_{g\in\cset{G}_{\le d}(I)} h_g g,
  \qquad
  \deg(h_g g)\le d
  \quad\text{whenever }h_g\ne0.
\]

A vector space basis of $I\cap\Q[X]_{\le d}$ suffices to compute
the reduced Gr\"obner basis of $I$ through degree $d$.

\begin{lemma}
\label{lem:truncated-groebner-conversion}
Let $I\subseteq\Q[X]$ be an ideal, let $|X|=n$, and let $d\ge0$.
Given an explicit rational vector space basis of
\[
  I_{\le d}\coloneq I\cap\Q[X]_{\le d},
\]
one can compute $\cset{G}_{\le d}(I)$ in time polynomial in
$\binom{n+d}{d}$ and the binary encoding length of the supplied
basis.
\end{lemma}

\begin{proof}
Order the monomials in $\cset{M}_d(X)$ in decreasing grlex
order, and form the coefficient matrix of the supplied basis.
Compute its reduced row echelon form and interpret each nonzero
row as a polynomial. Each row is monic; its leading monomial
is the monomial indexing its pivot column. Let $\cset{P}_d$ be the set
of these \emph{pivot monomials}, and write $r_m$ for the row
polynomial with pivot $m$.

The algorithm retains $r_m$ precisely when no other monomial
in $\cset{P}_d$ properly divides $m$. We prove that the retained rows
are exactly $\cset{G}_{\le d}(I)$.

The key observation is
\begin{equation}
\label{eq:truncated-pivots}
  \cset{P}_d
  =\{\LM_\prec(f):0\ne f\in I_{\le d}\}
  =\initial_\prec(I)\cap\cset{M}_d(X).
\end{equation}
For the first equality, consider a nonzero linear combination
of the echelon rows. Its leading monomial is the earliest pivot
whose row has a nonzero coefficient in that combination.

For the second equality, one inclusion follows from
$I_{\le d}\subseteq I$. Conversely, let
$m\in\initial_\prec(I)$ have degree at most $d$.
There is a nonzero $f\in I$ with
$\LM_\prec(f)\mid m$. Since grlex respects total
degree, $\deg f=\deg\LM_\prec(f).$ Consequently, $\frac{m}{\LM_\prec(f)}f$ belongs to $I_{\le d}$ and has leading monomial $m$.
This proves \eqref{eq:truncated-pivots}.

Every proper divisor of a monomial of degree at most $d$
also has degree at most $d$. Hence the divisibility-minimal
elements of $\cset{P}_d$ are precisely the minimal generators of
$\initial_\prec(I)$ having degree at most $d$.
The filtering step therefore selects exactly the required
leading monomials.

It remains to identify the corresponding polynomials.
A retained row $r_m$ is monic with leading monomial $m$.
Reduced row echelon form makes its coefficients zero at every
other pivot monomial. By \eqref{eq:truncated-pivots}, all its
tail monomials are therefore standard. Let
$g_m\in\cset{G}(I)$ have leading monomial $m$.
Degree compatibility gives $\deg g_m=\deg m\le d$.
Both $r_m$ and $g_m$ belong to $I$, are monic, and have the same
leading monomial and standard tails. Their difference belongs
to $I$ and is supported entirely on standard monomials.
A nonzero such difference would have its leading monomial
both inside and outside $\initial_\prec(I)$.
Thus $r_m=g_m$.

Finally, the coefficient matrix has at most $\binom{n+d}{d}$
rows and columns. Exact rational row reduction has polynomial
binary complexity; numerator and denominator sizes are controlled
by minors after clearing the input denominators. Filtering uses
at most $\binom{n+d}{d}^2$ monomial divisibility tests.

The construction also covers the boundary cases. If
$I_{\le d}=\{0\}$, the output is empty. If $I$ is the unit ideal,
every monomial is a pivot and only $1$ survives the filtering
step, giving the reduced basis $\{1\}$.
\end{proof}

For example, let $I=\langle x^2-x\rangle$ and $d=3$.
Row reduction of a vector space basis of $I_{\le3}$ gives
$x^3-x$ and $x^2-x$. Their pivot monomials are $x^3$ and $x^2$.
Since $x^2$ divides $x^3$, only $x^2-x$ is retained.
The truncated ideal space has dimension two, whereas the
truncated reduced Gr\"obner basis consists of one polynomial.

\begin{corollary}[Truncated Gr\"obner bases for CSP ideals]
\label{cor:truncated-groebner-dichotomy}
Fix a nonempty finite rational domain $D$, a finite language
$\Gamma$, and an integer $d\ge0$.
\begin{itemize}[noitemsep]
    \item If $\nu_d(\id_D)\in U_d$, then, given a $\CSP(\Gamma)$-instance
$\cset{P}$, one can compute
$\cset{G}_{\le d}(I(\cset{P}))$ in polynomial binary time.
\item 
If $\nu_d(\id_D)\notin U_d$, a polynomial-time algorithm
computing this truncated basis for all $\CSP(\Gamma)$-instances
would imply $\mathrm P=\mathrm{NP}$.
\end{itemize}
\end{corollary}

\begin{proof}
In the first case, \Cref{thm:dichotomy} computes a rational
vector space basis of $I(\cset{P})\cap\Q[X]_{\le d}$.
Apply \Cref{lem:truncated-groebner-conversion}. Since $d$ is
fixed, $\binom{n+d}{d}$ is polynomial in the number of variables.

For the second case, suppose a polynomial-time algorithm
computes $\cset{H}\coloneq\cset{G}_{\le d}(I(\cset{P})).$ Under grlex, division of a degree-at-most-$d$ polynomial by
the full reduced Gr\"obner basis never increases total degree.
No basis element of degree greater than $d$ can therefore
participate. It follows that
\[
  I(\cset{P})\cap\Q[X]_{\le d}
  =
  \Span\bigl\{
    qg:
    g\in \cset{H},\ q\text{ a monomial},\
    \deg q+\deg g\le d
  \bigr\}.
\]
Indeed, the displayed multiples belong to the truncated ideal
space, and division expresses every member of that space
as a sum of such multiples.

There are at most $\binom{n+d}{d}$ elements of $\cset{H}$ and at most
$\binom{n+d}{d}$ eligible monomial multipliers for each element.
If $\cset{H}$ is computed in polynomial binary time, these multiples
have a polynomial-size encoding. Rational linear algebra then
decides whether any query $f_0\in\Q[X]_{\le d}$ belongs to their
span. This would solve $\IMP_d(\Gamma)$ in polynomial time.
In the present case, \Cref{thm:dichotomy} makes that problem
coNP-complete, implying $\mathrm P=\mathrm{NP}$.
\end{proof}

\section{Acknowledgments}
A.S. and P.J. were partially supported by the ONR grant N00014-24-1-2470.

We used AI tools (GPT-5.6, GPT-6, and GPT-6.1)
over several months to explore and develop research ideas. The final work incorporates both human contributions and AI-generated ideas. The authors take full responsibility for the content and results of this work.

\bibliographystyle{abbrvnat}
\bibliography{references}

\end{document}